\documentclass[journal]{IEEEtran}
\usepackage[top=0.55in, bottom=0.55in, left=0.55in, right=0.55in]{geometry} 
\IEEEoverridecommandlockouts
\usepackage{amsmath,amsfonts}
\usepackage{amssymb}
\usepackage{mathtools}
\usepackage{algorithmic}
\usepackage{algorithm}
\usepackage{array}
\usepackage[font=small,labelfont=small]{caption}
\usepackage{textcomp}
\usepackage{stfloats}
\usepackage{subcaption}
\usepackage{dirtytalk}
\usepackage{cite}
\usepackage{url}
\usepackage{csquotes}
\usepackage{verbatim}
\usepackage{cuted}
\usepackage{balance}
\usepackage{amsthm}
\newtheorem{remark}{Remark}
\usepackage{graphicx}
\usepackage[table]{xcolor}
\definecolor{headblue}{RGB}{31,78,121}
\definecolor{groupblue}{RGB}{214,228,240}
\definecolor{rowgray}{RGB}{247,247,247}
\usepackage{hyperref}

\title{Energy Efficiency Maximization for Multi-Mode SWAN-Enabled EDMA Using RSMA}

\author{Vaibhav, Sagnik Bhattacharyya,~\IEEEmembership{Member,~IEEE}, Keshav Singh,~\IEEEmembership{Senior Member,~IEEE}, \\Chih-Peng Li,~\IEEEmembership{Fellow,~IEEE}, and Sudip Biswas,~\IEEEmembership{Senior Member,~IEEE}

\thanks{Vaibhav is with the Institute of Communications Engineering, National Sun Yat-sen University, Kaohsiung 80424, Taiwan and also with the Department of ECE, Indian Institute of Information Technology Guwahati, Assam 781015, India (e-mail: vaibhav23b@iiitg.ac.in).}

\thanks{Sagnik Bhattacharyya, Keshav Singh, and Chih-Peng Li are with the Institute of Communications Engineering, National Sun Yat-sen University, Kaohsiung 80424, Taiwan (e-mail: sagnikbhattacharyya95@gmail.com, keshav.singh@mail.nsysu.edu.tw, cpli@mail.nsysu.edu.tw).}

\thanks{Sudip Biswas is with the Department of ECE, Indian Institute of Information Technology Guwahati, Assam 781015, India (e-mail: sudip.biswas@ieee.org).}

}
\begin{document}
\maketitle

\begin{abstract}
Segmented waveguide-enabled pinching-antenna systems (SWANs) offer a promising architecture for realizing environment division multiple access (EDMA), while exploiting multiple guided modes further enhances their multi-user multiplexing capability. Motivated by these advantages, this paper investigates energy efficiency (EE) maximization for multi-mode SWAN-enabled EDMA employing downlink rate-splitting multiple access (RSMA). Under the proposed framework, multiple users are served through each guided mode by employing mode-based RSMA, thereby jointly exploiting the advantages of EDMA and multi-mode pinching-antenna system (PASS) frameworks. Accordingly, we characterize the achievable rates of the users while accounting for the propagation characteristics, interference, and operational availability of the waveguide segments. Subsequently, we formulate an EE maximization problem by jointly optimizing the pinching-antenna (PA) positions, common- and private-stream powers, common-rate allocations, and receive combining vectors. To solve the resulting mixed discrete-continuous non-convex problem, we propose a hierarchical optimization framework combining discrete particle swarm optimization, Dinkelbach’s method, and weighted minimum mean-square error-based block coordinate descent. Numerical results demonstrate the superior EE performance of the proposed scheme over the considered benchmark schemes, with PA position optimization yielding EE improvements of approximately 16\% and 42\% over uniform and random PA placement, respectively, at a maximum transmit power of 30 dBm. Furthermore, the results highlight the individual and combined benefits of waveguide segmentation, environment-domain multiplexing, mode-domain multiplexing, and RSMA in enhancing the overall system EE.
\end{abstract}


\vspace{-1.25em}

\section{Introduction}
\IEEEPARstart{T}{he} growing demands of sixth-generation (6G) wireless networks for higher data rates, massive connectivity, and enhanced energy efficiency (EE) necessitate greater flexibility in controlling wireless propagation conditions. However, conventional wireless systems have largely treated propagation characteristics, such as large-scale path loss, fading, and line-of-sight (LoS) blockage, as inherent impairments rather than controllable design parameters \cite{11488474}. To overcome this limitation, emerging technologies, such as reconfigurable intelligent surfaces (RISs) \cite{11372994,11429789,11587630}, fluid antennas (FAs) \cite{9264694,11456960}, and movable antennas (MAs) \cite{10318061,11130638}, have been investigated to reshape wireless channels through controllable signal reflections and flexible antenna positioning. \textit{Nevertheless, RIS-assisted systems face challenges associated with cascaded propagation losses, whereas the typically limited movement ranges of FAs and MAs restrict their ability to substantially mitigate large-scale path loss \cite{11551681,11755502}. These limitations motivate the development of more flexible antenna architectures capable of establishing favorable propagation conditions over larger spatial regions.}
\par To overcome the aforementioned limitations, pinching-antenna systems (PASS) have recently emerged as a promising architecture for flexible antenna deployment \cite{10945421,11169486}. In PASS, electromagnetic (EM) signals propagate through a low-loss dielectric waveguide, along which pinching antennas (PAs) can be selectively activated to radiate signals into free space. This enables the establishment of favorable LoS links and substantial mitigation of large-scale path loss through flexible PA positioning. Owing to these advantages and the growing demand for higher data rates, improved interference management, and enhanced spectral efficiency, several studies have investigated the integration of PASS with advanced multiple access (MA) techniques, such as non-orthogonal multiple access (NOMA) \cite{11719698} and rate-splitting multiple access (RSMA) and its variants \cite{11551681,11755502}. Nevertheless, existing PASS studies have predominantly focused on single-mode operation, which offers limited degrees of freedom (DoFs) per waveguide, thereby restricting its multiplexing capability. Although deploying additional waveguides can alleviate this limitation, doing so incurs increased hardware complexity and deployment costs \cite{zhao2026multi,xu2026multi}. To overcome these limitations, multi-mode PASS (MM-PASS) has been introduced, which exploits multiple guided modes within a single waveguide to facilitate mode-domain multiplexing \cite{zhao2026multi,xu2026multi,11593823}. A natural question that arises is whether a dedicated guided mode can be assigned to each user. However, such an approach requires the number of excited guided modes and associated radio-frequency (RF) chains to scale with the number of users, thereby increasing hardware complexity and posing additional EM design challenges \cite{zhao2026multi,xu2026multi,11593823}. Hence, a trade-off exists between multiplexing capability and implementation complexity. \textit{Despite these architectural advancements, both single-mode PASS (SM-PASS) and MM-PASS employing long continuous waveguides face two major challenges in downlink communications \cite{11348983}:}
\begin{itemize}
    \item \textbf{In-waveguide propagation loss:} Extending the waveguide to serve larger geographical regions increases the propagation distances between the feed point (FP) and the PAs, resulting in substantial in-waveguide signal attenuation.
    \item \textbf{Waveguide failure and repair:} Long continuous waveguides are more susceptible to failures and pose significant challenges in fault detection, repair, and replacement, thereby compromising system reliability and operational availability \cite{11677265}.
\end{itemize}
\textit{These limitations motivate the exploration of alternative waveguide architectures that offer reduced in-waveguide propagation loss and enhanced maintainability, thereby improving the scalability and reliability of PASS.}
\par To address the aforementioned challenges, segmented waveguide-enabled pinching-antenna systems (SWANs) have recently been introduced \cite{11348983}, wherein a long continuous dielectric waveguide is replaced by multiple shorter waveguide segments, each equipped with its own FP. Such a segmented architecture reduces in-waveguide propagation loss while preserving the flexibility of PA positioning. Furthermore, it enhances waveguide maintainability by facilitating fault detection, repair, and replacement at the segment level \cite{11348983,11677265}. Depending on the number of available RF chains and their connectivity to the waveguide segments, SWANs can operate under three fundamental protocols: \textit{segment selection} (SS), \textit{segment aggregation} (SA), and \textit{segment multiplexing} \cite{11348983}. While SS and SA employ a single RF chain, segment multiplexing employs dedicated RF chains for individual segments, enabling independent signal transmission across different segments. \textit{To further enhance multi-user connectivity within individual segments, the integration of SWANs with advanced MA techniques, such as NOMA and RSMA, represents a promising avenue. However, existing MA techniques primarily exploit conventional resource dimensions, such as time, frequency, code, power, and space.}
\par Beyond these conventional resource dimensions, environment division multiple access (EDMA) has recently emerged as a novel MA paradigm that exploits the wireless propagation environment itself as an additional resource dimension \cite{11488474}. The fundamental principle of EDMA stems from the notion that, by exploiting the characteristics of the propagation environment, \textbf{\textit{interference can be treated as a local rather than a global phenomenon}}. In particular, EDMA exploits propagation characteristics, such as LoS blockage and large-scale path loss, to strengthen desired links while suppressing interfering links, thereby facilitating the reuse of the same time-frequency resources across different spatial regions. Capitalizing on the aforementioned advantages of SWANs, the authors in \cite{11488474} demonstrated the feasibility of EDMA using a segmented waveguide architecture. However, similar to conventional communication resources, the available waveguide segments also constitute a limited resource owing to practical hardware and deployment constraints. This motivates the integration of EDMA with advanced MA techniques to accommodate multiple users within individual segments and further enhance resource utilization efficiency. Along this direction, the authors in \cite{Bhat2612:Performance,hari2026performance} investigated the integration of EDMA with NOMA, demonstrating its potential for enhancing multi-user communication performance. \textit{Nevertheless, the integration of EDMA with RSMA, particularly in the context of multi-mode SWANs (MM-SWAN), remains largely unexplored.}
\par Motivated by the aforementioned discussions, this paper investigates multi-mode SWAN-enabled EDMA employing RSMA to jointly leverage the benefits of waveguide segmentation, environment-domain multiplexing, mode-domain multiplexing, and flexible interference management. In particular, driven by the growing demand for energy-efficient wireless networks, we focus on EE maximization through the joint optimization of PA positions and transmission resources. The \textbf{main contributions} of this paper are summarized as follows:
\begin{table}[t]
\caption{List of Key Notations (Symbols and Descriptions in Each Row Correspond in Order)}
\label{tab:notation}
\centering
\footnotesize
\renewcommand{\arraystretch}{1.25}
\setlength{\tabcolsep}{3pt}
\begin{tabular}{@{}>{\raggedright\arraybackslash}p{0.30\columnwidth}>{\raggedright\arraybackslash}p{0.67\columnwidth}@{}}
\hline\hline
\rowcolor{headblue}
\multicolumn{1}{c}{\textcolor{white}{\textbf{Symbol}}} & \multicolumn{1}{c}{\textcolor{white}{\textbf{Description}}}\\ \hline
\rowcolor{groupblue}
\multicolumn{2}{c}{\textbf{System Parameters}}\\
$S$, $N$, $M$, $K$, $N_r$ & Numbers of: Segments, PAs per segment, Modes, Users per segment, and Receive antennas per user\\
\rowcolor{rowgray}
$\mathcal{U}_{s,k}$, $\psi_{s,n}$, $\mathcal{K}_{s,m}$ & User $k$ of segment $s$, PA $n$ of segment $s$, and Set of users served by mode $m$\\
$m_{s,n}$, $m_{s,k}$ & Mode of $\psi_{s,n}$ and Mode of $\mathcal{U}_{s,k}$\\
\rowcolor{rowgray}
$\mathbf{x}$, $x_{s,n}$, $\mathcal{X}_s$ & PA positions, PA coordinate, and Set of candidate positions\\
\rowcolor{groupblue}
\multicolumn{2}{c}{\textbf{Waveguide and Channel Parameters}}\\
$\beta_m$, $\eta_{s,n,m}$, $\mu_m$, $L$ & Propagation constant, PA-mode coupling, Coupling factor, and Interaction length\\
\rowcolor{rowgray}
$\nu_m$, $g_{s,n}$, $\mathbf{G}_s$ & Attenuation coefficient, In-waveguide coefficient, and In-waveguide matrix\\
$\vartheta_{t,n,s,k}$, $\phi$ & LoS indicator and Blockage parameter\\
\rowcolor{rowgray}
$\mathbf{H}^{\mathrm{eff}}_{t,s,k}$, $\mathbf{h}^{\mathrm{eff}}_{t,s,k,m}$ & Effective channel and Mode-$m$ effective channel\\
\rowcolor{groupblue}
\multicolumn{2}{c}{\textbf{Segment Availability Parameters}}\\
$\alpha_t$, $\gamma_t$, $\delta_t$, $A_t$ & State, Failure rate, Repair rate, and Steady-state availability of segment $t$\\
\rowcolor{groupblue}
\multicolumn{2}{c}{\textbf{Transmission and Rate Variables}}\\
$p^{\mathrm{c}}_{s,m}$, $p^{\mathrm{p}}_{s,m,k}$, $P_{t,m}$ & Common-stream power, Private-stream power, and Total mode power\\
\rowcolor{rowgray}
$\mathbf{v}^{\mathrm{c}}_{s,k}$, $\mathbf{v}^{\mathrm{p}}_{s,k}$ & Common-stream combiner and Private-stream combiner\\
$\Gamma^{\mathrm{c}}_{s,k}$, $\Gamma^{\mathrm{p}}_{s,k}$, $R^{\mathrm{c}}_{s,k}$, $R^{\mathrm{p}}_{s,k}$ & Common SINR, Private SINR, Common rate, and Private rate\\
\rowcolor{rowgray}
$\overline{R}^{\mathrm{c}}_{s,m}$, $\overline{R}_{s,k}$, $C_{s,m,k}$ & Availability-aware common rate, Availability-aware user rate, and Common-rate allocation\\
\rowcolor{groupblue}
\multicolumn{2}{c}{\textbf{Performance and Optimization}}\\
$R_{\mathrm{sum}}$, $\mathrm{EE}$, $R^{\min}_{s,k}$ & Sum rate, Energy efficiency, and Minimum rate\\
\rowcolor{rowgray}
$P_{\mathrm{tx}}$, $P_{\mathrm{tot}}$, $P_{\max}$ & Transmit power, Total power, and Maximum transmit power\\
$\iota$ & Dinkelbach parameter\\
\rowcolor{rowgray}
$\mathbf{Z}^{(i)}_f$, $\mathbf{B}^{\star(i)}$ & Configuration of particle $f$ and Global-best configuration (D-PSO)\\
\rowcolor{groupblue}
\multicolumn{2}{c}{\textbf{Mathematical Operators}}\\
$(\cdot)^T$, $(\cdot)^H$ & Transpose and Hermitian transpose\\
\rowcolor{rowgray}
$\|\cdot\|_2$, $|\cdot|$ & Euclidean norm and Absolute value\\
$\mathbb{E}[\cdot]$, $\Re\{\cdot\}$, $\odot$ & Expectation, Real part, and Element-wise product\\
\hline\hline
\end{tabular}
\vspace{-1.25em}
\end{table}
\begin{itemize}
    \item \textbf{Multi-mode SWAN-enabled EDMA using downlink RSMA:} We propose a multi-mode SWAN-enabled EDMA framework employing downlink RSMA (EDMA-RSMA (MM)) to jointly exploit segment- and mode-domain multiplexing while facilitating flexible interference management. Accordingly, we characterize the effective mode-domain channels by accounting for phase-matching-based mode-selective radiation, in-waveguide propagation, and free-space propagation with LoS blockage. Furthermore, we adopt a correlation-based user-to-mode assignment strategy and derive the corresponding received signal, signal-to-interference-plus-noise ratio (SINR), and achievable rate expressions by accounting for co-mode, inter-mode, and inter-segment interference, as well as waveguide segment availability. The resulting model reveals that co-mode interference cannot be suppressed by receive combining, which motivates the adoption of RSMA.
    \item \textbf{EE maximization and optimization:} We formulate an EE maximization problem by jointly optimizing the PA positions, common- and private-stream powers, common-rate allocations, and receive combining vectors. To solve the resulting mixed discrete-continuous non-convex optimization problem, we propose a hierarchical optimization framework combining discrete particle swarm optimization (D-PSO), Dinkelbach's method, and weighted minimum mean-square error (WMMSE)-based block coordinate descent (BCD).
    \item \textbf{Performance evaluation and comparison:} Through extensive numerical results, we evaluate the impact of various system parameters on the EE of the proposed framework. Furthermore, we compare its performance against several benchmark schemes, including multi-mode SWAN-enabled EDMA employing downlink NOMA and SDMA, single-mode SWAN-enabled EDMA employing downlink RSMA, NOMA, and SDMA, and conventional PASS employing downlink RSMA, NOMA, and SDMA. These comparisons highlight the individual and combined benefits of waveguide segmentation, environment-domain multiplexing, mode-domain multiplexing, and RSMA in enhancing the overall system EE.
\end{itemize}
\par \textit{\textbf{Organization of the paper:}} The remainder of this paper is organized as follows: Section~\ref{sec:system_model} presents the system model, including the channel, availability, and RSMA transmission models. Section~\ref{sec:problem_formulation} formulates the EE maximization problem. Section~\ref{sec:proposed_solution} presents the proposed hierarchical optimization framework. Section~\ref{sec:results} presents the numerical results, and Section~\ref{sec:conclusion} concludes the paper.
\par \textit{\textbf{Notations Used:}} Scalars, vectors, and matrices are denoted by lower-case, boldface lower-case, and boldface upper-case letters, respectively. The principal symbols used throughout the paper are summarized in Table~\ref{tab:notation}.

\section{System model}
\label{sec:system_model}
\begin{figure}[t]
    \centering
    \includegraphics[width=0.5\textwidth]{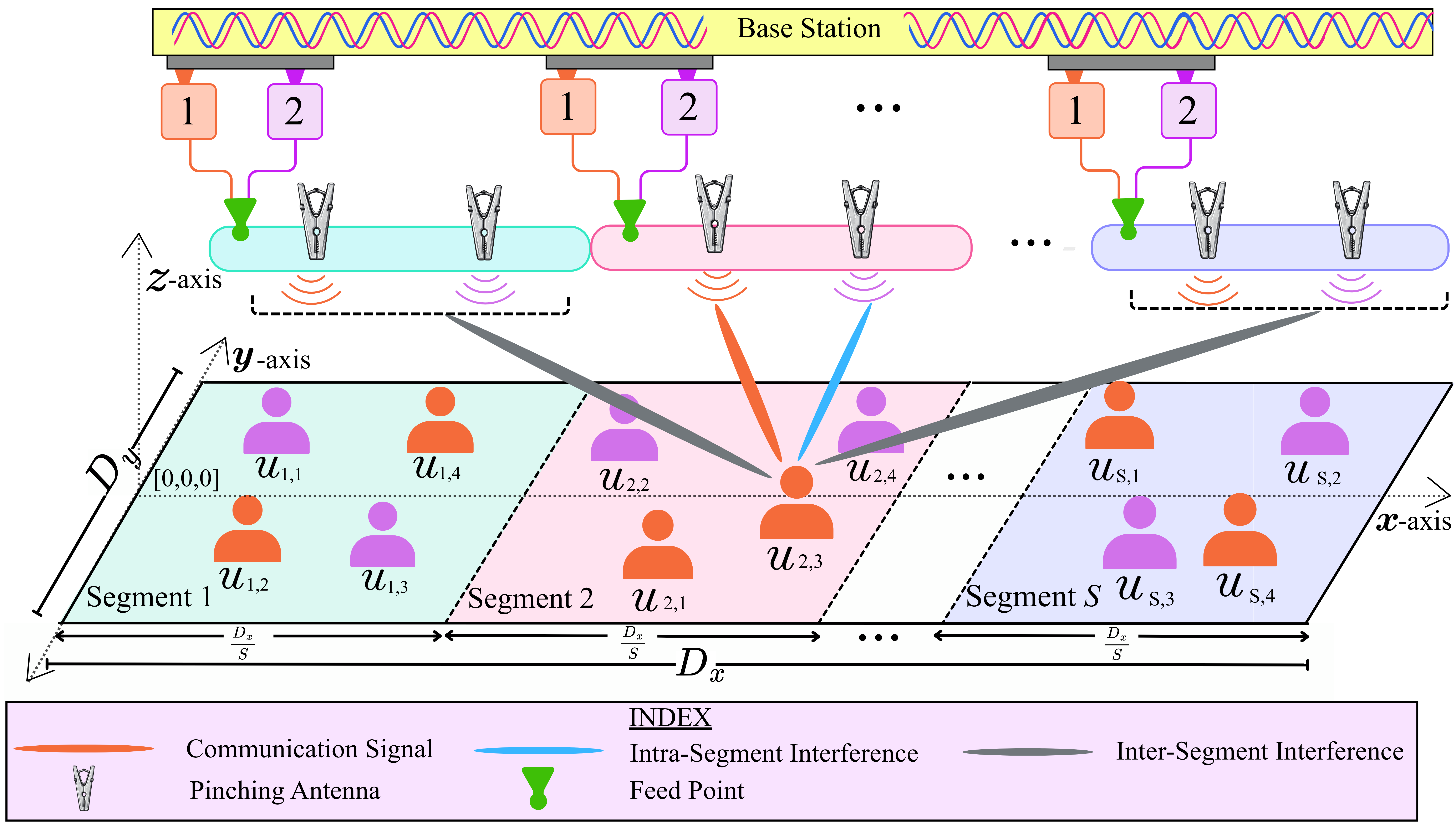}
    \caption{An illustration of the proposed multi-mode SWAN-enabled EDMA system employing downlink RSMA for $M=2$ and $K=4$.}
    \label{fig:system_model}
\end{figure}
Let us consider a multi-mode SWAN-enabled EDMA system in which the base station (BS) employs downlink RSMA to serve users in a rectangular area of size $D_x\times D_y$ as illustrated in \figurename{~\ref{fig:system_model}}. The entire service area is partitioned into $S$ equal-sized segments, indexed by $s\in\{1,\ldots,S\}$, each having dimensions $\frac{D_x}{S}\times D_y$. Accordingly, the spatial boundaries of the $s^{th}$ segment along the $x$-axis are given by $x_s^{\min}=\frac{(s-1)D_x}{S}$ and $x_s^{\max}=\frac{sD_x}{S}$, while those along the $y$-axis extend from $\frac{-D_y}{2}$ to $\frac{D_y}{2}$. Now, each such segment comprises $K$ users, indexed by $k\in\{1,\ldots,K\}$, where the $k^{th}$ user in the $s^{th}$ segment is denoted by $\mathcal{U}_{s,k}$ and is located at $\mathbf{r}^{\mathrm{U}}_{s,k}=[x^{\mathrm{U}}_{s,k},y^{\mathrm{U}}_{s,k},0]^T$, with $x_s^{\min}\leq x^{\mathrm{U}}_{s,k}\leq x_s^{\max}$ and $\lvert y^{\mathrm{U}}_{s,k}\rvert\leq \frac{D_y}{2}$. Furthermore, each user is equipped with an $N_r$-element uniform linear array (ULA) oriented along the $x$-axis, with an inter-element spacing of $d_r$.
\par To facilitate downlink communication with the users in each segment, the BS is equipped with a SWAN where each waveguide segment is deployed along the $x$-axis at height $z_{\mathrm{w}}$ above the service region. Following the concept of segment multiplexing, each waveguide segment is independently fed by the BS and comprises $N$ PAs indexed by $n\in\{1,\ldots, N\}$. The $n^{th}$ PA in the $s^{th}$ segment is denoted by $\psi_{s,n}$ and is located at $\mathbf{r}_{s,n}=[x_{s,n},0,z_{\mathrm{w}}]^T$. The positions of the PAs within each waveguide segment are subject to the following constraints:
\begin{subequations}
\begin{align}
    &x_s^{\min}\leq x_{s,n}\leq x_s^{\max}, && \forall s,\;n, \label{eq:pa_bound}\\
    %\end{align}
    %\begin{align}
    &x_{s,n+1}-x_{s,n}\geq d_{\min}, && \forall s,\;n\in\{1,\ldots,N-1\}. \label{eq:pa_spacing}
\end{align}
\end{subequations}
where the former restricts the placement of each PA to its corresponding waveguide segment, while the latter ensures a minimum inter-PA spacing of $d_{\min}$ to mitigate mutual coupling. 
\par Now, as the number of users within each segment increases, the limited DoFs offered by single-mode waveguide operation may restrict the multi-user multiplexing capability and hardware resource utilization efficiency \cite{11593823}. Although these limitations can be alleviated by deploying additional waveguides, doing so incurs increased hardware complexity and deployment costs \cite{xu2026multimode}. To circumvent these issues, we exploit the intrinsic multi-mode capability of dielectric waveguides, thereby enhancing the available DoFs through mode-domain multiplexing without requiring additional physical waveguides. Accordingly, each waveguide segment supports $M$ orthogonal guided modes, indexed by $m\in\{1,\ldots,M\}$, each characterized by a distinct propagation constant and transverse field distribution. Each guided mode is excited through a dedicated RF chain, where the FP associated with the $m^{th}$ guided mode in the $s^{th}$ segment is located at $\mathbf{r}_{s,m}^{\mathrm{FD}}=[x_{s,m}^{\mathrm{FD}},0,z_{\mathrm{w}}]^T$, with $x_{s,m}^{\mathrm{FD}}\leq x_s^{\min}$, such that the signals propagate along the positive $x$ direction. Furthermore, following the mode-selection (MS) protocol in \cite{11593823} each PA is configured to selectively radiate its assigned guided mode. Accordingly, let $m_{s,n}\in\{1,\ldots,M\}$ denote the guided mode assigned to $\psi_{s,n}$ and the set of PA indices associated with the $m^{th}$ guided mode in the $s^{th}$ segment is defined as $\mathcal{N}_{s,m}\triangleq\{n:m_{s,n}=m\}$. Now, it can be argued that assigning a dedicated guided mode to each user eliminates co-mode interference. However, such an allocation requires the number of excited guided modes and associated RF chains to scale with the number of users, thereby increasing hardware complexity. Moreover, the realization of mode-selective power radiation across multiple PAs introduces additional design challenges \cite{11593823}. Hence, to strike a balance between multiplexing capability and implementation complexity, we consider a scenario wherein $K>M$. Accordingly, the users within each segment are divided into $M$ groups, each served by a distinct guided mode where $m_{s,k}\in\{1,\ldots,M\}$ denotes the guided mode assigned to $\mathcal{U}_{s,k}$. Since users associated with the same guided mode share the same transmission resources, they experience co-mode interference. To effectively manage this interference, we employ mode-based RSMA, wherein each guided mode carries a common stream intended for all users associated with that mode and individual private streams intended for the respective users.
%Having established the architecture of the considered multimode SWAN-enabled EDMA system, we next describe the underlying mode-selective radiation mechanism, followed by the channel modeling, user-to-mode assignment, waveguide availability modeling, and the associated RSMA signal modelling framework.

\vspace{-0.75em}
\subsection{\textbf{Phase-matching-based radiation}}
\label{subsec:phase_matching}
% \begin{figure}[t]
%     \centering
%     \includegraphics[width=0.9\linewidth]{Results/MODE_Propagation.eps}
%     \caption{Power radiation ratio $|\eta_{s,p,m}|^2$ versus the PA propagation constant $\beta_{s,p}$, with $\beta_1=638.8$~rad/m, $\beta_2=999.0$~rad/m, $L=\frac{2\pi}{\beta_2-\beta_1}$, $\mu_1=1$, and $\mu_2\in\{0.3,1\}$.}
%     \label{fig:mode_propagation}
% \end{figure}
To enable mode-selective radiation under the adopted MS protocol, the PAs exploit the phase-matching properties of the guided modes. The propagation constant of the $m^{th}$ guided mode is given by $\beta_m=k_0n_{\mathrm{eff},m}$, where $k_0=\frac{2\pi}{\lambda}$ denotes the free-space wavenumber, $\lambda$ is the carrier wavelength, and $n_{\mathrm{eff},m}$ is the effective refractive index of the corresponding guided mode \cite{xu2026multimode}. Following \cite{11593823,xu2026multimode}, the electromagnetic coupling coefficient between $\psi_{s,n}$, characterized by $\beta_{s,n}$, and the $m^{th}$ guided mode is given by $\eta_{s,n,m}=\mu_m\mathcal{C}_{s,n,m}$, where $\mu_m\in[0,1]$ denotes the coupling factor and 
\begin{equation}
\mathcal{C}_{s,n,m}=e^{\frac{j\Delta\beta_{s,n,m}L}{2}}\operatorname{sinc}\!\left(\frac{\Delta\beta_{s,n,m}L}{2\pi}\right)
\label{eq:phase_matching}
\end{equation}
represents the phase-matching response, with $\Delta\beta_{s,n,m}=\beta_{s,n}-\beta_m$ denoting the mismatch between the propagation constants, $L$ representing the interaction length, and $\operatorname{sinc}(x)\triangleq\frac{\sin(\pi x)}{\pi x}$.
\par Now, under the adopted MS protocol, $\psi_{s,n}$ is tuned to its assigned mode by setting $\beta_{s,n}=\beta_{m_{s,n}}$, thereby yielding $\eta_{s,n,m_{s,n}}=\mu_{m_{s,n}}$. For $m\neq m_{s,n}$, the phase-matching response $\mathcal{C}_{s,n,m}$ vanishes whenever $\frac{(\beta_{m_{s,n}}-\beta_m)L}{2\pi}$ is a nonzero integer. Accordingly, for guided modes with equally spaced propagation constants separated by $\Delta\beta_{\mathrm{g}}$, choosing $L=\frac{2\pi}{\Delta\beta_{\mathrm{g}}}$ ensures that the phase-matching responses of all unmatched modes lie at their respective nulls, as illustrated for the two-mode case in~\cite{xu2026multimode}. Neglecting residual power leakage into unmatched modes due to hardware imperfections, the coupling coefficient under the ideal MS protocol can be expressed as
\begin{equation}
\eta_{s,n,m}=
\begin{cases}
\mu_m, & m=m_{s,n},\\
0, & m\neq m_{s,n}.
\end{cases}
\label{eq:mode_selection_coupling}
\end{equation}
Consequently, each PA selectively extracts and radiates power from its assigned guided mode without extracting power from the remaining modes. %Having established the underlying mode-selective radiation mechanism, we next characterize the channels associated with in-waveguide and free-space signal propagation.

\subsection{\textbf{Channel model}}
\label{subsec:channel_model}
Building upon the mode-selective radiation mechanism described in Section \ref{subsec:phase_matching}, we characterize the end-to-end channel by accounting for signal propagation within the waveguide, followed by free-space propagation from the PAs to the users. The corresponding channel coefficients are subsequently combined to obtain the effective mode-domain channel.

\subsubsection{\textbf{In-waveguide propagation}}
The signal carried by the guided mode $m_{s,n}$ is excited at the corresponding FP $\mathbf{r}_{s,m_{s,n}}^{\mathrm{FD}}$ and propagates along the $s^{th}$ waveguide segment towards $\psi_{s,n}$. Since the FPs and the PAs lie along the same propagation axis, the corresponding in-waveguide propagation distance is given by
\begin{equation}
d_{s,n}^{\mathrm{WG}}=\left\lVert\mathbf{r}_{s,n}-\mathbf{r}_{s,m_{s,n}}^{\mathrm{FD}}\right\rVert_2=x_{s,n}-x_{s,m_{s,n}}^{\mathrm{FD}},
\label{eq:wg_distance}
\end{equation}
where $\lVert\cdot\rVert_2$ denotes the Euclidean norm. During its propagation along the waveguide, the signal experiences both attenuation and phase accumulation, characterized by $e^{-\left(\nu_{m_{s,n}}+j\beta_{m_{s,n}}\right)d_{s,n}^{\mathrm{WG}}}$, where $\nu_{m_{s,n}}$ denotes the in-waveguide attenuation coefficient associated with the guided mode $m_{s,n}$ \cite{10976621,11558589}. Furthermore, since each PA extracts a fraction of the power carried by its assigned guided mode, the power available at $\psi_{s,n}$ depends on the power extracted by the preceding PAs associated with the same guided mode \cite{11348983,xu2026multimode}. Accordingly, the in-waveguide propagation coefficient associated with $\psi_{s,n}$ can be given as 
\begin{equation}
g_{s,n}\!=\!\eta_{s,n,m_{s,n}}\,e^{-(\nu_{m_{s,n}}+j\beta_{m_{s,n}})d_{s,n}^{\mathrm{WG}}}\!\!\prod_{n'\in\mathcal{I}_{s,n}}\sqrt{1-|\eta_{s,n',m_{s,n}}|^2},
\label{eq:wg_coefficient}
\end{equation}
where $\mathcal{I}_{s,n}\triangleq\{n':n'<n,\ m_{s,n'}=m_{s,n}\}$ denotes the set of preceding PA indices associated with the same guided mode as $\psi_{s,n}$. Under the ideal MS protocol described in \eqref{eq:mode_selection_coupling}, the product term in \eqref{eq:wg_coefficient} can be given as $(1-\mu_{m_{s,n}}^2)^{\frac{\lvert\mathcal{I}_{s,n}\rvert}{2}}$. Subsequently, the in-waveguide propagation coefficients associated with the $N$ PAs and $M$ guided modes of the $s^{th}$ waveguide segment are collected into the matrix $\mathbf{G}_s\in\mathbb{C}^{N\times M}$, whose entries are given by
\begin{equation}
[\mathbf{G}_s]_{n,m}=
\begin{cases}
g_{s,n}, & m=m_{s,n},\\
0, & m\neq m_{s,n}.
\end{cases}
\label{eq:G_matrix}
\end{equation}
Owing to the adopted MS protocol, each row of $\mathbf{G}_s$ contains at most one nonzero entry, corresponding to the guided mode assigned to the respective PA.

\subsubsection{\textbf{Free-space channel with LoS blockage}}

Upon radiation from the PAs, the signals propagate through free space towards the users. Since all waveguide segments simultaneously operate over the same frequency resources, each user may receive signals from both its serving and non-serving segments. Accordingly, let $t\in\{1,\ldots,S\}$ denote the index of a transmitting segment, which may differ from the serving segment $s$ of user $\mathcal{U}_{s,k}$. The free-space propagation distance between $\psi_{t,n}$ and $\mathcal{U}_{s,k}$ is given by $d^{\mathrm{FS}}_{t,n,s,k}=\left\lVert\mathbf{r}_{t,n}-\mathbf{r}^{\mathrm{U}}_{s,k}\right\rVert_2$. Furthermore, let $\vartheta_{t,n,s,k}\in\{0,1\}$ denote the LoS availability indicator of the corresponding link, where $\vartheta_{t,n,s,k}=1$ indicates the existence of a LoS link and $\vartheta_{t,n,s,k}=0$ indicates its blockage. Owing to the localized deployment of the PAs, the intra-segment links are assumed to be LoS, i.e., $\vartheta_{s,n,s,k}=1$ as considered in \cite{Bhat2612:Performance,bhattacharyya2026secrecy}. Accordingly, for $t\neq s$, $\vartheta_{t,n,s,k}$ is modeled as an independent Bernoulli random variable which can be given as \cite{11488474, Bhat2612:Performance, bhattacharyya2026secrecy}
\begin{equation}
\Pr\left(\vartheta_{t,n,s,k}=1\right)=e^{-\phi \left(d^{\mathrm{FS}}_{t,n,s,k}\right)^{2}}=e^{-\phi \left\lVert\mathbf{r}_{t,n}-\mathbf{r}^{\mathrm{U}}_{s,k}\right\rVert_2^{2}},
\label{eq:los_prob}
\end{equation}
where $\phi$ denotes the blockage parameter. Consequently, the free-space propagation coefficient between $\psi_{t,n}$ and $\mathcal{U}_{s,k}$ can be expressed as
\begin{align}
\rho_{t,n,s,k}=\vartheta_{t,n,s,k}\frac{\lambda}{4\pi d^{\mathrm{FS}}_{t,n,s,k}}e^{-jk_0d^{\mathrm{FS}}_{t,n,s,k}}.
\label{eq:fs_coefficient}
\end{align}
Owing to the distributed deployment of the PAs along each waveguide segment, their spatial separation can be comparable to their distances from the users. Hence, a spherical-wave propagation model is adopted across the PAs, wherein each PA-to-user link is characterized by its individual propagation distance and angle \cite{10945421}. In contrast, since the aperture of the receive ULA, given by $(N_r-1)d_r$, is assumed to be sufficiently small relative to the corresponding PA-to-user distance, a plane-wave approximation is adopted across the receive antennas. Accordingly, the direction cosine associated with the signal arriving at $\mathcal{U}_{s,k}$ from $\psi_{t,n}$ is given by $\sin\theta_{t,n,s,k}=\frac{x_{t,n}-x^{\mathrm{U}}_{s,k}}{d^{\mathrm{FS}}_{t,n,s,k}}$ and the corresponding normalized receive array response vector is expressed as
\begin{equation}
\mathbf{a}(\theta)=\frac{1}{\sqrt{N_r}}\left[1, e^{-jk_0d_r\sin\theta}, \cdots, e^{-jk_0d_r(N_r-1)\sin\theta}\right]^{T}.
\label{eq:array_response}
\end{equation}
Thus, the free-space channel vector between $\psi_{t,n}$ and $\mathcal{U}_{s,k}$ is given by $\mathbf{h}^{\mathrm{FS}}_{t,n,s,k}=\rho_{t,n,s,k}\mathbf{a}(\theta_{t,n,s,k})\in\mathbb{C}^{N_r\times1}$. By stacking the free-space channel vectors associated with all $N$ PAs of the $t^{th}$ waveguide segment, the corresponding free-space channel matrix is obtained as
\begin{equation}
\mathbf{H}^{\mathrm{FS}}_{t,s,k}=\left[\mathbf{h}^{\mathrm{FS}}_{t,1,s,k},\ldots,\mathbf{h}^{\mathrm{FS}}_{t,N,s,k}\right]\in\mathbb{C}^{N_r\times N}.
\label{eq:fs_matrix}
\end{equation}
%Having characterized both the in-waveguide and free-space propagation channels, we next establish the effective mode-domain channel between each transmitting waveguide segment and the respective users.

\subsubsection{\textbf{Effective mode-domain channel}}
Having characterized the in-waveguide and free-space propagation channels, the effective mode-domain channel from the $t^{th}$ waveguide segment to $\mathcal{U}_{s,k}$ is obtained by cascading the corresponding channel matrices and can be expressed as
\begin{equation}
\mathbf{H}^{\mathrm{eff}}_{t,s,k}=\mathbf{H}^{\mathrm{FS}}_{t,s,k}\mathbf{G}_t\in\mathbb{C}^{N_r\times M}.
\label{eq:effective_channel}
\end{equation}
Now, owing to the adopted MS protocol, only the PAs assigned to a particular guided mode contribute to its effective channel. Accordingly, using \eqref{eq:G_matrix} and \eqref{eq:fs_matrix}, the effective channel vector associated with the $m^{th}$ guided mode of the $t^{th}$ waveguide segment, corresponding to the $m^{th}$ column of $\mathbf{H}^{\mathrm{eff}}_{t,s,k}$, can be expressed as 
\begin{equation}
\mathbf{h}^{\mathrm{eff}}_{t,s,k,m}=\sum_{n\in\mathcal{N}_{t,m}}g_{t,n}\,\mathbf{h}^{\mathrm{FS}}_{t,n,s,k}\in\mathbb{C}^{N_r\times1}.
\label{eq:mode_channel}
\end{equation}
It can be observed here that the effective channel associated with each guided mode depends on the spatial configuration of its assigned PAs through both the in-waveguide and free-space propagation coefficients. Consequently, different guided modes may offer different effective channel gains to a given user. Hence, to efficiently utilize the available modal resources while accounting for the effective channel gains, inter-user channel correlations, and distribution of users across the guided modes, we adopt a correlation-based user-to-mode assignment strategy, as discussed in the following sub-section.

\vspace{-0.5em}
\subsection{\textbf{Correlation-based user-to-mode assignment}}
\label{subsec:user_mode_assignment}
Since multiple users may share the same guided mode, an appropriate user-to-mode assignment is desirable to facilitate a balanced and channel-aware distribution of users across the available guided modes. Motivated by the channel-aware user grouping strategies in \cite{ali2016mimonoma,kim2015uplink}, we adopt a correlation-based user-to-mode assignment strategy that jointly accounts for the effective channel gains, inter-user channel correlations, and load distribution across the guided modes. Accordingly, to avoid overloading individual guided modes, the number of users assigned to each mode is constrained as 
\begin{equation}
    \left\lvert\mathcal{K}_{s,m}\right\rvert\leq K_m^{\max}, \!\!\!\!\quad K_m^{\max}\in\left\{\left\lfloor \frac{K}{M}\right\rfloor,\left\lceil \frac{K}{M}\right\rceil\right\},\!\!\!\!\quad \sum_m K_m^{\max}=K,
    \label{Constraint_1}
\end{equation}
where $\mathcal{K}_{s,m}\triangleq\{k:m_{s,k}=m\}$ denotes the set of user indices associated with the $m^{th}$ guided mode in the $s^{th}$ segment. To facilitate the user-to-mode assignment, the normalized channel gain of $\mathcal{U}_{s,k}$ associated with the $m^{th}$ guided mode and the inter-user channel correlation between $\mathcal{U}_{s,k}$ and $\mathcal{U}_{s,\ell}$ are respectively defined as
\begin{equation}
\!\!\bar{\chi}_{s,k,m}\!=\!\frac{\left\lVert\mathbf{h}^{\mathrm{eff}}_{s,s,k,m}\right\rVert_2^2}{\max_{k'}\left\lVert\mathbf{h}^{\mathrm{eff}}_{s,s,k',m}\right\rVert_2^2},\quad
c_{s,k,\ell}\!=\!\frac{\left\lvert\bar{\mathbf{h}}_{s,k}^H\bar{\mathbf{h}}_{s,\ell}\right\rvert}{\left\lVert\bar{\mathbf{h}}_{s,k}\right\rVert_2\left\lVert\bar{\mathbf{h}}_{s,\ell}\right\rVert_2},
\label{eq:gain_corr}
\end{equation}
where $\bar{\mathbf{h}}_{s,k}=\mathrm{vec}\left(\mathbf{H}^{\mathrm{eff}}_{s,s,k}\right)$. Each guided mode is initially assigned the unassigned user with the highest normalized channel gain. The remaining users are then assigned in descending order of their maximum normalized channel gains as
\begin{equation}
m_{s,k}=\arg\max_{m\in\mathcal{F}_{s,k}}\Big(\bar{\chi}_{s,k,m}-\varepsilon\max_{\ell\in\mathcal{K}_{s,m}}c_{s,k,\ell}\Big),
\label{eq:mode_assignment}
\end{equation}
where $\varepsilon\geq0$ denotes the weighting factor associated with the correlation penalty, and $\mathcal{F}_{s,k}$ denotes the set of guided modes with remaining capacity for which the correlation between $\mathcal{U}_{s,k}$ and each previously assigned user remains below a predefined threshold $c_{\mathrm{th}}$. If $\mathcal{F}_{s,k}=\emptyset$, the correlation threshold is relaxed while retaining the capacity constraint in \eqref{Constraint_1}. Since the effective channels depend on the PA positions, the user-to-mode assignment is recomputed for each candidate PA configuration and remains fixed during the subsequent power and rate allocation process. Note that setting $\varepsilon=0$ and $c_{\mathrm{th}}=1$ reduces the proposed strategy to a conventional channel gain-based assignment. In this work, $\varepsilon$ and $c_{\mathrm{th}}$ are selected empirically, and their values are listed in Table~\ref{tab:params}.
\begin{remark}
In the considered LoS-dominated environment, closely located users may experience similar propagation distances and angles with respect to the PAs, resulting in highly correlated effective channels. The correlation penalty in \eqref{eq:mode_assignment} discourages such users from sharing the same guided mode, thereby promoting channel diversity within each mode. Although this does not directly suppress co-mode interference, it accounts for the spatial channel characteristics of the users in addition to their effective channel gains and the load distribution across the guided modes. It should be noted that the adopted strategy serves as a low-complexity preliminary step to obtain a balanced and channel-aware user distribution. The focus of this work is not to optimize the user-to-mode assignment itself, but to investigate the EE benefits of integrating RSMA with multimode SWAN-enabled EDMA through the joint optimization of PA positions and transmission resources.
\end{remark}

\vspace{-0.65em}
\subsection{\textbf{Waveguide failure, repair, and availability model}}
\label{subsec:availability}
In practical PASS deployments, waveguide failures and subsequent repairs affect their operational availability \cite{11677265}. Since segment failures affect both user connectivity and inter-segment interference, we incorporate waveguide availability into the considered system model. Accordingly, following \cite{11677265}, each waveguide segment is modeled as a two-state continuous-time Markov chain (CTMC), comprising an operational state and a failed state. Let $\alpha_t\in\{0,1\}$ denote the instantaneous state of the $t^{th}$ waveguide segment, where $\alpha_t=1$ indicates that the segment is operational, whereas $\alpha_t=0$ indicates its failure. The operational lifetime and repair time of the $t^{th}$ waveguide segment are assumed to be exponentially distributed with failure and repair rates $\gamma_t$ and $\delta_t$, respectively. Furthermore, the failure and repair processes across the waveguide segments are assumed to be independent. Accordingly, the steady-state availability of the $t^{th}$ waveguide segment is given by \cite{11677265}
\begin{equation}
A_t=\Pr\{\alpha_t=1\}=\mathbb{E}[\alpha_t]=\frac{\delta_t}{\gamma_t+\delta_t}.
\label{eq:availability}
\end{equation}
Since the PA positions and transmission resources are optimized prior to the realization of the instantaneous segment states, the proposed framework relies on their statistical availability. Consequently, the availability of the serving segment determines the fraction of time its associated users can be served, whereas the availability of the non-serving segments influences the average inter-segment interference.

\vspace{-0.65em}
\subsection{\textbf{Signal model}}
\label{subsec:signal_model}
%Building upon the channel, user-to-mode assignment, and waveguide availability models established in the preceding subsections, we now characterize the signal transmission, reception, achievable rates, and EE under the adopted mode-based RSMA framework.
\subsubsection{\textbf{Signal Transmission and Reception}}
Under the adopted mode-based RSMA framework, each guided mode carries a common stream intended for all its associated users and individual private streams intended for the respective users \cite{9831440}. Let $d_{s,m}^{\mathrm{c}}$ and $d_{s,m,k}^{\mathrm{p}}$ denote the modulated common symbol and the modulated private symbol intended for $\mathcal{U}_{s,k}$, respectively, transmitted over the $m^{th}$ guided mode of the $s^{th}$ waveguide segment, where all symbols are assumed to be independent and of unit power. The common and private streams are formed following the principles of 1-layer RSMA \cite{11367373,10906512}. Accordingly, the transmit signal of the $m^{th}$ guided mode of the $s^{th}$ waveguide segment is given by
\begin{equation}
w_{s,m}=\sqrt{p_{s,m}^{\mathrm{c}}}\,d_{s,m}^{\mathrm{c}}+\sum_{k\in\mathcal{K}_{s,m}}\sqrt{p_{s,m,k}^{\mathrm{p}}}\,d_{s,m,k}^{\mathrm{p}},
\label{eq:tx_signal}
\end{equation}
where $p_{s,m}^{\mathrm{c}}$ and $p_{s,m,k}^{\mathrm{p}}$ denote the transmit powers allocated to the corresponding common and private streams, respectively\footnote{Since the PAs associated with each guided mode share a common RF chain, independent PA-wise digital precoding is not feasible. Consequently, the superimposed signal is radiated by the corresponding PAs, whose channel contributions are coherently summed as in \eqref{eq:mode_channel}, consistent with \cite{10945421,11755502,11612902}. Although cross-mode digital precoding is feasible owing to the dedicated RF chains, we restrict our attention to mode-specific transmission in accordance with the adopted user-to-mode assignment strategy.}. Subsequently, the transmit signal vector associated with the $s^{th}$ waveguide segment is given by $\mathbf{w}_s=[w_{s,1},\ldots,w_{s,M}]^T$, while the total transmit power allocated to the $m^{th}$ guided mode of the $t^{th}$ waveguide segment is given by $P_{t,m}=p_{t,m}^{\mathrm{c}}+\sum_{\ell\in\mathcal{K}_{t,m}}p_{t,m,\ell}^{\mathrm{p}}$. Now, accounting for the effective mode-domain channels and the instantaneous availability of the waveguide segments, the signal received at $\mathcal{U}_{s,k}$ associated with the guided mode $m_{s,k}$ of the $s^{th}$ waveguide segment can be expressed as 
\begin{equation}
\begin{aligned}
\mathbf{y}_{s,k}&=\sum_{t=1}^{S}\alpha_t\,\mathbf{H}^{\mathrm{eff}}_{t,s,k}\mathbf{w}_t+\mathbf{n}_{s,k}\\
&=\sum_{t=1}^{S}\sum_{m=1}^{M}\alpha_t\,\mathbf{h}^{\mathrm{eff}}_{t,s,k,m}\,w_{t,m}+\mathbf{n}_{s,k},
\end{aligned}
\label{eq:received_signal}
\end{equation}
where $\mathbf{n}_{s,k}\sim\mathcal{CN}(\mathbf{0},\sigma^2\mathbf{I}_{N_r})$ denotes the additive white Gaussian noise (AWGN) vector. To facilitate signal decoding while mitigating inter-mode and inter-segment interference, we employ minimum mean-square error (MMSE)-based receive combining. Now, let $\mathbf{v}_{s,k}^{\mathrm{c}},\mathbf{v}_{s,k}^{\mathrm{p}}\in\mathbb{C}^{N_r\times1}$ denote the receive combining vectors employed by $\mathcal{U}_{s,k}$ for common- and private-stream decoding, respectively. Given that its serving waveguide segment is operational, $\mathcal{U}_{s,k}$ first decodes the common stream associated with its assigned guided mode $m_{s,k}$ from $(\mathbf{v}_{s,k}^{\mathrm{c}})^H\mathbf{y}_{s,k}$ while treating the remaining streams as interference. Subsequently, the decoded common stream is removed through successive interference cancellation (SIC), yielding 
\begin{equation}
\mathbf{y}_{s,k}^{\mathrm{p}}=\mathbf{y}_{s,k}-\mathbf{h}^{\mathrm{eff}}_{s,s,k,m_{s,k}}\sqrt{p_{s,m_{s,k}}^{\mathrm{c}}}\,d_{s,m_{s,k}}^{\mathrm{c}}.
\label{eq:sic_signal}
\end{equation}
For tractability, we consider perfect SIC. Finally, $\mathcal{U}_{s,k}$ decodes its intended private stream from $(\mathbf{v}_{s,k}^{\mathrm{p}})^H\mathbf{y}_{s,k}^{\mathrm{p}}$, while treating the remaining streams as interference.

\subsubsection{\textbf{SINR and Achievable Rates}}

As discussed in Section \ref{subsec:availability}, the availability of the waveguide segments influences both the achievable rates of their associated users and the inter-segment interference. Given that the serving segment of $\mathcal{U}_{s,k}$ is operational, i.e., $\alpha_s=1$, the interference experienced from the non-serving waveguide segments depends on their instantaneous states. For analytical tractability, we characterize the inter-segment interference through its statistical average. Since $\alpha_t^2=\alpha_t$, the interference power contributed by the $t^{th}$ waveguide segment is weighted by $\mathbb{E}[\alpha_t^2]=A_t$.
\par Now, for an arbitrary nonzero receive combining vector $\mathbf{v}$, the aggregate inter-mode interference, average inter-segment interference, and noise power after receive combining can be expressed as
\begin{equation}
\begin{split}
J_{s,k}(\mathbf{v})=&\underbrace{\sum_{m\neq m_{s,k}}\left\lvert\mathbf{v}^H\mathbf{h}^{\mathrm{eff}}_{s,s,k,m}\right\rvert^2P_{s,m}}_{\text{Inter-Mode Interference}}+\\
&\underbrace{\sum_{t\neq s}A_t\sum_{m=1}^{M}\left\lvert\mathbf{v}^H\mathbf{h}^{\mathrm{eff}}_{t,s,k,m}\right\rvert^2P_{t,m}}_{\text{Average Inter-Segment Interference}}+\underbrace{\sigma^2\left\lVert\mathbf{v}\right\rVert_2^2}_{\text{Noise}}.
\end{split}
\label{eq:interference}
\end{equation}
Accordingly, using \eqref{eq:received_signal} and \eqref{eq:sic_signal}, the SINRs associated with the decoding of the common and private streams at $\mathcal{U}_{s,k}$ are respectively expressed as
\begin{align}
\Gamma_{s,k}^{\mathrm{c}}&=\frac{\left\lvert(\mathbf{v}_{s,k}^{\mathrm{c}})^H\mathbf{h}^{\mathrm{eff}}_{s,s,k,m_{s,k}}\right\rvert^2 p_{s,m_{s,k}}^{\mathrm{c}}}{\left\lvert(\mathbf{v}_{s,k}^{\mathrm{c}})^H\mathbf{h}^{\mathrm{eff}}_{s,s,k,m_{s,k}}\right\rvert^2\displaystyle\sum_{\ell\in\mathcal{K}_{s,m_{s,k}}}p_{s,m_{s,k},\ell}^{\mathrm{p}}+J_{s,k}(\mathbf{v}_{s,k}^{\mathrm{c}})},\label{eq:sinr_c}\\
%\end{align}
%\begin{align}
\Gamma_{s,k}^{\mathrm{p}}&=\frac{\left\lvert(\mathbf{v}_{s,k}^{\mathrm{p}})^H\mathbf{h}^{\mathrm{eff}}_{s,s,k,m_{s,k}}\right\rvert^2 p_{s,m_{s,k},k}^{\mathrm{p}}}{\left\lvert(\mathbf{v}_{s,k}^{\mathrm{p}})^H\mathbf{h}^{\mathrm{eff}}_{s,s,k,m_{s,k}}\right\rvert^2\displaystyle\sum_{\substack{\ell\in\mathcal{K}_{s,m_{s,k}}\\ \ell\neq k}}p_{s,m_{s,k},\ell}^{\mathrm{p}}+J_{s,k}(\mathbf{v}_{s,k}^{\mathrm{p}})}.\label{eq:sinr_p}
\end{align}
It can be observed from the above SINR expressions that the desired signal and the co-mode interfering streams experience the same effective channel gain. Consequently, unlike inter-mode and inter-segment interference, co-mode interference cannot be independently suppressed through receive combining and is instead managed through rate splitting and power allocation. The corresponding rates of the common and private streams can be given as $R_{s,k}^{\mathrm{c}}=\log_2\left(1+\Gamma_{s,k}^{\mathrm{c}}\right)$ and $R_{s,k}^{\mathrm{p}}=\log_2\left(1+\Gamma_{s,k}^{\mathrm{p}}\right)$. Now, since the common stream associated with each guided mode must be successfully decoded by all its associated users, and communication is feasible only when their serving waveguide segment is operational, the availability-weighted common-stream rate associated with the $m^{th}$ guided mode of the $s^{th}$ waveguide segment is given by
\begin{equation}
\overline{R}_{s,m}^{\mathrm{c}}=A_s\min_{k\in\mathcal{K}_{s,m}}R_{s,k}^{\mathrm{c}}.
\label{eq:common_rate}
\end{equation}
Considering $C_{s,m,k}\geq0$ as the portion of the availability-weighted common-stream rate allocated to $\mathcal{U}_{s,k}$, we have $\sum_{k\in\mathcal{K}_{s,m}}C_{s,m,k}\leq\overline{R}_{s,m}^{\mathrm{c}}$. Thus, the overall achievable rate of $\mathcal{U}_{s,k}$ can be given as
\begin{equation}
\overline{R}_{s,k}=C_{s,m_{s,k},k}+A_sR_{s,k}^{\mathrm{p}}.
\label{eq:user_rate}
\end{equation}
\begin{remark}
    Owing to the convexity of $\log_2\left(1+\frac{S_d}{z}\right)$ with respect to $z>0$ for $S_d\geq 0$, where $S_d$ denotes the desired signal power and $z$ denotes the interference-plus-noise power after receive combining, Jensen's inequality establishes that, for fixed receive combining vectors, the rates obtained using the statistically averaged inter-segment interference constitute lower bounds on their corresponding rates averaged over the instantaneous states of the non-serving waveguide segments. Hence, the adopted interference characterization provides a conservative estimate of the achievable rates.
\end{remark}

\subsubsection{\textbf{Energy Efficiency}}
Having characterized the achievable rates of the users in the preceding subsection, we now define the EE of the considered SWAN-enabled EDMA system. Accordingly, using \eqref{eq:user_rate}, the overall achievable sum rate of the considered system can be expressed as
\begin{equation}
R_{\mathrm{sum}}=\sum_{s=1}^{S}\sum_{k=1}^{K}\overline{R}_{s,k}.
\label{eq:R_sum}
\end{equation}
Furthermore, accounting for the transmit powers allocated to the common and private streams across all guided modes of the waveguide segments, the total allocated transmit power at the BS is given by
\begin{equation}
\!\!P_{\mathrm{tx}}=\sum_{s=1}^{S}\sum_{m=1}^{M}P_{s,m}\!=\sum_{s=1}^{S}\sum_{m=1}^{M}\left(p_{s,m}^{\mathrm{c}}+\sum_{k\in\mathcal{K}_{s,m}}p_{s,m,k}^{\mathrm{p}}\right).
\label{eq:P_tx}
\end{equation}
Accordingly, the total power consumption of the considered system is modeled as $P_{\mathrm{tot}}=\frac{P_{\mathrm{tx}}}{\zeta}+P_{\mathrm{cir}}$, where $\zeta\in(0,1]$ denotes the power amplifier efficiency, and $P_{\mathrm{cir}}$ represents the static circuit power consumption \cite{7446253, 11123791, zappone2015energy, baghel2024hpa}. Consequently, the EE of the considered system can be given as
\begin{equation}
\mathrm{EE}=\frac{R_{\mathrm{sum}}}{P_{\mathrm{tot}}}.
\label{eq:EE}
\end{equation}

\section{Problem formulation and proposed solution}
\subsection{\textbf{Problem Formulation}}
\label{sec:problem_formulation}
In this sub-section, we formulate the EE maximization problem for the considered multi-mode SWAN-enabled downlink EDMA system employing RSMA. Let $\mathbf{p}^{\mathrm{c}}=\{p_{s,m}^{\mathrm{c}}\}\in\mathbb{R}_{+}^{SM}$, $\mathbf{p}^{\mathrm{p}}=\{p_{s,m,k}^{\mathrm{p}}\}\in\mathbb{R}_{+}^{SK}$, $\mathbf{C}=\{C_{s,m,k}\}\in\mathbb{R}_{+}^{SK}$, $\mathbf{V}=\{\mathbf{v}_{s,k}^{\mathrm{c}},\mathbf{v}_{s,k}^{\mathrm{p}}\}$ with $\mathbf{v}_{s,k}^{\mathrm{c}},\mathbf{v}_{s,k}^{\mathrm{p}}\in\mathbb{C}^{N_r\times1}$, and $\mathbf{x}=\{x_{s,n}\}\in\mathbb{R}^{SN}$ denote the sets of common-stream powers, private-stream powers, common-rate allocations, receive combining vectors, and PA positions, respectively. In practice, each PA can only be placed at a finite number of candidate positions along its corresponding waveguide segment. Accordingly, $x_{s,n}$ is restricted to a discrete set $\mathcal{X}_s$, comprising $N_{\mathrm{slot}}$ candidate positions within the $s^{th}$ waveguide segment. Furthermore, while the PA-to-mode assignment remains fixed, the user-to-mode assignment depends on the PA positions, as discussed in Section \ref{subsec:user_mode_assignment}. Accordingly, the EE maximization problem can be formulated as
\begin{subequations}
\label{Prob:P0}
\begin{align}
\hspace{-0.75em}\mathcal{P}_0:\ \max_{\mathbf{p}^{\mathrm{c}},\mathbf{p}^{\mathrm{p}},\mathbf{C},\mathbf{V},\mathbf{x}}\quad
&\mathrm{EE}\label{prob:objective}\\
\mathrm{s.t.}\quad
&P_{\mathrm{tx}}\leq P_{\max},\label{prob:power}\\
&\sum_{k\in\mathcal{K}_{s,m}}C_{s,m,k}\leq\overline{R}_{s,m}^{\mathrm{c}},\quad \forall s,m,\label{prob:common_rate}\\
&\overline{R}_{s,k}\geq R_{s,k}^{\min},\quad \forall s,k,\label{prob:min_rate}\\
&x_{s,n}\in\mathcal{X}_s,\quad \forall s,n,\label{prob:discrete}\\
&\eqref{eq:pa_bound},\ \eqref{eq:pa_spacing},\label{prob:geometry}\\
&p_{s,m}^{\mathrm{c}},\,p_{s,m,k}^{\mathrm{p}},\,C_{s,m,k}\geq0,\quad \forall s,m,k.\label{prob:nonneg}
\end{align}
\end{subequations}
Here, constraint \eqref{prob:power} restricts the total allocated transmit power at the BS to its maximum permissible value $P_{\max}$. Note that the common and private streams share a single power budget, and the power split between them is optimized. Constraint \eqref{prob:common_rate} ensures that the aggregate common-rate allocation among the users associated with each guided mode does not exceed the corresponding availability-weighted common-stream rate. Constraint \eqref{prob:min_rate} ensures that each user satisfies its minimum rate requirement, $R_{s,k}^{\min}$. Furthermore, constraints \eqref{prob:discrete} and \eqref{prob:geometry} restrict the PA positions to the candidate positions within their corresponding waveguide segments while ensuring the minimum inter-PA spacing. Finally, constraint \eqref{prob:nonneg} ensures the non-negativity of the allocated transmit powers and common-rate allocations.
\par It can be observed that $\mathcal{P}_0$ is a mixed discrete-continuous non-convex optimization problem owing to the fractional nature of the objective function, the nonlinear coupling among the transmit powers, receive combining vectors, and PA positions in the SINR expressions, and the non-smooth minimum operator in \eqref{eq:common_rate}. Moreover, the dependence of the user-to-mode assignment on the discrete PA positions further complicates the optimization problem. To address these challenges, we propose a hierarchical optimization framework, as discussed in the following sub-section.

\subsection{\textbf{Proposed solution}}
\label{sec:proposed_solution}
To solve the formulated EE maximization problem $\mathcal{P}_0$, we adopt a hierarchical optimization framework comprising three nested layers. The outer layer optimizes the discrete PA positions using discrete particle swarm optimization (D-PSO). For each candidate PA configuration, the middle layer addresses the fractional EE objective using Dinkelbach’s method, while the inner layer employs a weighted minimum mean-square error (WMMSE)-based block coordinate descent (BCD) approach to jointly optimize the transmit powers, common-rate allocations, and receive combining vectors. The overall procedure is summarized in Algorithm~\ref{alg:joint}.

\subsubsection{\textbf{Dinkelbach-based transformation}}
\label{subsec:dinkelbach}
For a fixed PA configuration $\mathbf{x}$, the effective mode-domain channels and the corresponding user-to-mode assignments remain fixed. Consequently, the optimization problem $\mathcal{P}_0$ reduces to a fractional optimization problem with respect to $\mathbf{p}^{\mathrm{c}}$, $\mathbf{p}^{\mathrm{p}}$, $\mathbf{C}$, and $\mathbf{V}$. To address the fractional nature of the objective function, we employ Dinkelbach’s method \cite{dinkelbach1967, zappone2015energy}, which transforms the fractional optimization problem into a sequence of subtractive optimization problems parameterized by $\iota\geq0$. Accordingly, the transformed optimization problem can be formulated as
\begin{subequations}\label{Prob:P1}
\begin{align}
\mathcal{P}_1:\ \max_{\mathbf{p}^{\mathrm{c}},\mathbf{p}^{\mathrm{p}},\mathbf{C},\mathbf{V}}\quad
&R_{\mathrm{sum}}-\iota P_{\mathrm{tot}}\label{prob:p1_obj}\\
\mathrm{s.t.}\quad
&\eqref{prob:power}\text{--}\eqref{prob:min_rate},\ \eqref{prob:nonneg}.\label{prob:p1_cons}
\end{align}
\end{subequations}
The optimal EE, denoted by $\iota^\star$, is attained when the optimal objective value of $\mathcal{P}_1$ equals 0 \cite{dinkelbach1967, zappone2015energy}. Accordingly, initializing $\iota^{(0)}=0$, the Dinkelbach parameter is iteratively updated as
\begin{equation}
\iota^{(\tau+1)}=\frac{R_{\mathrm{sum}}^{(\tau)}}{P_{\mathrm{tot}}^{(\tau)}},
\label{eq:dinkelbach_update}
\end{equation}
where $\tau$ denotes the Dinkelbach iteration index, while $R_{\mathrm{sum}}^{(\tau)}$ and $P_{\mathrm{tot}}^{(\tau)}$ denote the achievable sum rate and total power consumption, respectively, obtained by solving $\mathcal{P}_1$ for $\iota^{(\tau)}$. The iterative procedure is terminated when $R_{\mathrm{sum}}^{(\tau)}-\iota^{(\tau)}P_{\mathrm{tot}}^{(\tau)}\leq\epsilon_{\mathrm{D}}$, where $\epsilon_{\mathrm{D}}$ denotes the predefined convergence tolerance. This iterative procedure forms the middle loop of Algorithm~\ref{alg:joint} (lines 7--16), where $\iota$ is initialized in line 6, the stopping criterion is checked in lines 12--14, and $\iota$ is updated in line 15. Nevertheless, despite eliminating the fractional structure of the original objective function, $\mathcal{P}_1$ remains non-convex owing to the coupling among the optimization variables through the achievable rate expressions. To address this issue, we employ a WMMSE-based reformulation, as discussed in the following sub-section.

\subsubsection{\textbf{WMMSE reformulation}}
\label{subsec:wmmse}
To address the non-convexity of $\mathcal{P}_1$, we exploit the relationship between the achievable rate and the MMSE. Let $q_{s,m}^{\mathrm{c}}=\sqrt{p_{s,m}^{\mathrm{c}}}$ and $q_{s,m,k}^{\mathrm{p}}=\sqrt{p_{s,m,k}^{\mathrm{p}}}$ denote the common- and private-stream transmit amplitudes, respectively, collectively represented by $\mathbf{q}$. Accordingly, the MSEs associated with the decoding of the common and private streams at $\mathcal{U}_{s,k}$ are given by
\begin{equation}
\begin{split}
e_{s,k}^{\mathrm{c}}&=\mathbb{E}\Big[\big|(\mathbf{v}_{s,k}^{\mathrm{c}})^H\mathbf{y}_{s,k}-d_{s,m_{s,k}}^{\mathrm{c}}\big|^2\Big],\\
e_{s,k}^{\mathrm{p}}&=\mathbb{E}\Big[\big|(\mathbf{v}_{s,k}^{\mathrm{p}})^H\mathbf{y}_{s,k}^{\mathrm{p}}-d_{s,m_{s,k},k}^{\mathrm{p}}\big|^2\Big],
\end{split}
\label{eq:mse_def}
\end{equation}
where, conditioned on $\alpha_s=1$, the expectation is taken over the transmitted symbols, AWGN, and instantaneous states of the non-serving waveguide segments. Using \eqref{eq:received_signal} and \eqref{eq:sic_signal}, the MSEs can be expanded as
\begin{align}
e_{s,k}^{\mathrm{c}}&\!=\!(\mathbf{v}_{s,k}^{\mathrm{c}})^H\boldsymbol{\Sigma}_{s,k}^{\mathrm{c}}\mathbf{v}_{s,k}^{\mathrm{c}}\!-\!2\Re\{(\mathbf{v}_{s,k}^{\mathrm{c}})^H\mathbf{h}_{s,k}\}q_{s,m_{s,k}}^{\mathrm{c}}+1,\label{eq:mse_common}\\
e_{s,k}^{\mathrm{p}}&\!=\!(\mathbf{v}_{s,k}^{\mathrm{p}})^H\boldsymbol{\Sigma}_{s,k}^{\mathrm{p}}\mathbf{v}_{s,k}^{\mathrm{p}}\!-\!2\Re\{(\mathbf{v}_{s,k}^{\mathrm{p}})^H\mathbf{h}_{s,k}\}q_{s,m_{s,k},k}^{\mathrm{p}}+1,\label{eq:mse_private}
\end{align}
where $\mathbf{h}_{s,k}\triangleq\mathbf{h}^{\mathrm{eff}}_{s,s,k,m_{s,k}}$, and the received signal covariance matrices before and after SIC, following the interference characterization in \eqref{eq:interference}, are respectively given by
\begin{align}
\boldsymbol{\Sigma}_{s,k}^{\mathrm{c}}=&\sum_{m=1}^{M}P_{s,m}\,\mathbf{h}^{\mathrm{eff}}_{s,s,k,m}(\mathbf{h}^{\mathrm{eff}}_{s,s,k,m})^H\notag+\\&\sum_{t\neq s}A_t\sum_{m=1}^{M}P_{t,m}\,\mathbf{h}^{\mathrm{eff}}_{t,s,k,m}(\mathbf{h}^{\mathrm{eff}}_{t,s,k,m})^H+\sigma^2\mathbf{I}_{N_r},\label{eq:sigma_common}\\
%\end{align}
%\begin{align}
\boldsymbol{\Sigma}_{s,k}^{\mathrm{p}}=&\boldsymbol{\Sigma}_{s,k}^{\mathrm{c}}-(q_{s,m_{s,k}}^{\mathrm{c}})^2\mathbf{h}_{s,k}\mathbf{h}_{s,k}^H.\label{eq:sigma_private}
\end{align}
For fixed $\mathbf{q}$, the MSEs in \eqref{eq:mse_common} and \eqref{eq:mse_private} are minimized by the MMSE-based receive combining vectors
\begin{equation}
\begin{split}
\mathbf{v}_{s,k}^{\mathrm{c}}&=(\boldsymbol{\Sigma}_{s,k}^{\mathrm{c}})^{-1}\mathbf{h}_{s,k}q_{s,m_{s,k}}^{\mathrm{c}},\\
\mathbf{v}_{s,k}^{\mathrm{p}}&=(\boldsymbol{\Sigma}_{s,k}^{\mathrm{p}})^{-1}\mathbf{h}_{s,k}q_{s,m_{s,k},k}^{\mathrm{p}},
\end{split}
\label{eq:mmse}
\end{equation}
which yield the minimum MSEs
\begin{equation}
e_{s,k}^{\mathrm{c},\star}=\big(1+\Gamma_{s,k}^{\mathrm{c}}\big)^{-1},\quad
e_{s,k}^{\mathrm{p},\star}=\big(1+\Gamma_{s,k}^{\mathrm{p}}\big)^{-1},
\label{eq:min_mse}
\end{equation}
where the SINRs are evaluated using the MMSE combiners in \eqref{eq:mmse}, with zero SINR assigned when the desired stream has zero power or a zero effective channel. Now, introducing the auxiliary weights $\omega_{s,k}^{\mathrm{c}},\omega_{s,k}^{\mathrm{p}}>0$, collectively represented by $\boldsymbol{\omega}$, the augmented weighted MSEs (WMSEs) are defined as
\begin{equation}
\begin{split}
\xi_{s,k}^{\mathrm{c}}&=\omega_{s,k}^{\mathrm{c}}e_{s,k}^{\mathrm{c}}-\ln\omega_{s,k}^{\mathrm{c}},\\
\xi_{s,k}^{\mathrm{p}}&=\omega_{s,k}^{\mathrm{p}}e_{s,k}^{\mathrm{p}}-\ln\omega_{s,k}^{\mathrm{p}}.
\end{split}
\label{eq:wmse}
\end{equation}
For fixed combiners, the WMSEs are minimized by
\begin{equation}
\omega_{s,k}^{\mathrm{c}}=\frac{1}{e_{s,k}^{\mathrm{c}}},\qquad \omega_{s,k}^{\mathrm{p}}=\frac{1}{e_{s,k}^{\mathrm{p}}}.
\label{eq:weights}
\end{equation}
Consequently, exploiting the rate-WMMSE relationship~\cite{shi2011iteratively, majidzadeh2024hybrid}, we obtain
\begin{equation}
R_{s,k}^{\mathrm{c}}\geq\frac{1-\xi_{s,k}^{\mathrm{c}}}{\ln 2},\quad R_{s,k}^{\mathrm{p}}\geq\frac{1-\xi_{s,k}^{\mathrm{p}}}{\ln 2},
\label{eq:rate_wmmse}
\end{equation}
where equality holds when the receive combining vectors and auxiliary weights attain their optimal values in \eqref{eq:mmse} and \eqref{eq:weights}, respectively. In Algorithm~\ref{alg:joint}, the receive combiners and auxiliary weights are updated in closed form in line 9 using the above expressions.

\subsubsection{\textbf{Power and Common-Rate Allocation}}
\label{subsec:power_allocation}
For fixed $\mathbf{V}$ and $\boldsymbol{\omega}$, the rates in $\mathcal{P}_1$ are replaced by their WMSE-based lower bounds in \eqref{eq:rate_wmmse}. To handle the minimum operator in \eqref{eq:common_rate}, we introduce an auxiliary variable $t_{s,m}^{\mathrm{c}}$ satisfying
\begin{equation}
t_{s,m}^{\mathrm{c}}\leq\frac{A_s}{\ln 2}\big(1-\xi_{s,k}^{\mathrm{c}}\big),\quad\forall s,m,\ k\in\mathcal{K}_{s,m}.
\label{eq:common_aux}
\end{equation}
Furthermore, using \eqref{eq:user_rate}, the sum rate in \eqref{eq:R_sum} can be given as
\begin{equation}
R_{\mathrm{sum}}=\sum_{s=1}^{S}\sum_{m=1}^{M}\sum_{k\in\mathcal{K}_{s,m}}C_{s,m,k}+\sum_{s=1}^{S}\sum_{k=1}^{K}A_sR_{s,k}^{\mathrm{p}},
\label{eq:Rsum_exact}
\end{equation}
which, using \eqref{eq:rate_wmmse}, can be lower bounded as
\begin{equation}
\begin{split}
R_{\mathrm{sum}}\geq&\sum_{s=1}^{S}\sum_{m=1}^{M}\sum_{k\in\mathcal{K}_{s,m}}C_{s,m,k}\\
&+\frac{1}{\ln 2}\sum_{s=1}^{S}\sum_{k=1}^{K}A_s\big(1-\xi_{s,k}^{\mathrm{p}}\big)\triangleq\widetilde{R}_{\mathrm{sum}},
\end{split}
\label{eq:Rsum_wmmse}
\end{equation}
with equality when $\mathbf{V}$ and $\boldsymbol{\omega}$ attain their optimal values in \eqref{eq:mmse} and \eqref{eq:weights}, respectively. Replacing $R_{\mathrm{sum}}$ with $\widetilde{R}_{\mathrm{sum}}$ in the objective of $\mathcal{P}_1$, multiplying by $-\ln 2$, and dropping the constant term $\sum_{s,k}A_s$, we obtain
\begin{subequations}
\label{Prob:P2}
\begin{align}
\mathcal{P}_2:\ \min_{\mathbf{q},\mathbf{C},\mathbf{t}^{\mathrm{c}}}\quad&\sum_{s=1}^{S}\sum_{k=1}^{K}A_s\xi_{s,k}^{\mathrm{p}}+\iota\ln 2\,P_{\mathrm{tot}}\notag\\&-\ln 2\sum_{s=1}^{S}\sum_{m=1}^{M}\sum_{k\in\mathcal{K}_{s,m}}C_{s,m,k}\label{prob:p2_obj}\\\mathrm{s.t.}\quad
&\eqref{eq:common_aux},\label{prob:p2_common}\\
&\sum_{k\in\mathcal{K}_{s,m}}C_{s,m,k}\leq t_{s,m}^{\mathrm{c}},\quad\forall s,m,\label{prob:p2_alloc}\\
&C_{s,m_{s,k},k}+\frac{A_s}{\ln 2}\big(1-\xi_{s,k}^{\mathrm{p}}\big)\geq R_{s,k}^{\min},\ \forall s,k,\label{prob:p2_qos}\\
&\sum_{s=1}^{S}\sum_{m=1}^{M}\Big((q_{s,m}^{\mathrm{c}})^2+\!\!\sum_{k\in\mathcal{K}_{s,m}}\!\!(q_{s,m,k}^{\mathrm{p}})^2\Big)\leq P_{\max},\label{prob:p2_power}\\
&\mathbf{q},\ \mathbf{C},\ \mathbf{t}^{\mathrm{c}}\geq\mathbf{0}.\label{prob:p2_nonneg}
\end{align}
\end{subequations}
where $\mathbf{t}^{\mathrm{c}}=\left\{t_{s,m}^{\mathrm{c}}\right\}$. Constraints \eqref{prob:p2_common}--\eqref{prob:p2_nonneg} represent common-stream decodability, common-rate allocation, minimum rate requirements, transmit power budget, and non-negativity, respectively. For fixed $\mathbf{V}$ and $\boldsymbol{\omega}$, the WMSEs and $P_{\mathrm{tot}}$ are convex quadratic functions of $\mathbf{q}$. Hence, $\mathcal{P}_2$ is a convex quadratically constrained quadratic program and can be solved using CVX in each BCD iteration (line 10 of Algorithm~\ref{alg:joint}). Furthermore, owing to \eqref{eq:rate_wmmse}, any feasible solution of $\mathcal{P}_2$ also satisfies the corresponding constraints of $\mathcal{P}_1$.

\begin{remark}
\label{rem:power_split}
Although no explicit power-ordering constraint is imposed in $\mathcal{P}_0$ or $\mathcal{P}_2$, the optimized solutions in the considered numerical scenarios allocate higher power to the common stream than to the individual private streams. This can be attributed to the fact that the common stream must be successfully decoded by all users associated with the corresponding guided mode while treating all co-mode private streams as interference. Furthermore, by enabling partial decoding of co-mode interference, RSMA provides greater flexibility in satisfying the QoS requirements of users experiencing weaker channel conditions with lower transmit power, thereby contributing to its superior EE performance over NOMA and SDMA in the considered setup.
\end{remark}

\subsubsection{\textbf{BCD Algorithm and Convergence}}
\label{subsec:bcd}
For a given $\iota$, we solve $\mathcal{P}_1$ through a BCD approach by iteratively updating three blocks of variables: (i) the receive combining vectors $\mathbf{V}$ using \eqref{eq:mmse}, (ii) the auxiliary weights $\boldsymbol{\omega}$ using \eqref{eq:weights}, and (iii) the transmit amplitudes and common-rate allocations $\{\mathbf{q},\mathbf{C},\mathbf{t}^{\mathrm{c}}\}$ by solving $\mathcal{P}_2$. Steps (i) and (ii) minimize the WMSEs for fixed $\mathbf{q}$, preserving the feasibility of the current solution, while step (iii) minimizes the objective of $\mathcal{P}_2$ for fixed $\mathbf{V}$ and $\boldsymbol{\omega}$. Consequently, starting from a feasible solution, the objective values of the WMMSE-based formulation are monotonically non-increasing and bounded below, thereby ensuring their convergence \cite{shi2011iteratively}. The BCD iterations are terminated when $\frac{\left\lVert\mathbf{q}^{(b)}-\mathbf{q}^{(b-1)}\right\rVert_2}{\left\lVert\mathbf{q}^{(b-1)}\right\rVert_2}\leq \epsilon_{\mathrm{BCD}}$, where $b$ denotes the BCD iteration index and $\epsilon_{\mathrm{BCD}}>0$ is the predefined convergence tolerance. This BCD procedure forms the inner loop of Algorithm~\ref{alg:joint} (lines 8--11). Since the BCD approach does not guarantee the global optimality of $\mathcal{P}_1$, the global optimality of the resulting Dinkelbach-based solution is not guaranteed. Nevertheless, numerical results demonstrate the convergence of the proposed approach.

\subsubsection{\textbf{D-PSO for PA-position Optimization}}
\label{subsec:dpso}
The discrete PA positions are optimized using D-PSO \cite{kennedy1995particle, 11593823}. Let $\mathbf{Z}_f^{(i)}\in\{1,\ldots,N_{\mathrm{slot}}\}^{S\times N}$ denote the slot-index matrix of the $f^{th}$ particle at iteration $i$, where $f\in\{1,\ldots,N_{\mathrm{par}}\}$ and $N_{\mathrm{par}}$ is the number of particles. For each candidate configuration, the effective channels and user-to-mode assignments are updated, and the EE obtained through the Dinkelbach-BCD procedure determines the particle fitness. If no feasible solution is obtained, the fitness is set to $-\infty$. Accordingly, the particle velocity is updated as
\begin{equation}
\begin{split}
\mathbf{W}_f^{(i+1)}=
&a_0\mathbf{W}_f^{(i)}+a_1\boldsymbol{\Upsilon}_{1,f}^{(i)}\odot\big(\mathbf{B}_f^{(i)}-\mathbf{Z}_f^{(i)}\big)+\\
&\hspace{27mm}a_2\boldsymbol{\Upsilon}_{2,f}^{(i)}\odot\big(\mathbf{B}^{\star(i)}-\mathbf{Z}_f^{(i)}\big),
\end{split}
\label{eq:dpso_velocity}
\end{equation}
where $a_0$, $a_1$, and $a_2$ are the inertia, cognitive, and social coefficients, respectively, $\boldsymbol{\Upsilon}_{1,f}^{(i)}$ and $\boldsymbol{\Upsilon}_{2,f}^{(i)}$ are random matrices with entries uniformly distributed over $[0,1]$, and $\odot$ denotes the element-wise multiplication. Furthermore, $\mathbf{B}_f^{(i)}$ and $\mathbf{B}^{\star(i)}$ denote the personal-best and global-best configurations, respectively. The slot indices are subsequently updated as $\mathbf{Z}_f^{(i+1)}=\mathrm{round}(\mathbf{Z}_f^{(i)}+\mathbf{W}_f^{(i+1)})$, clipped to $[1,N_{\mathrm{slot}}]$, sorted within each segment, and repaired to satisfy \eqref{eq:pa_spacing}. To mitigate premature convergence, each slot index is randomly reassigned to a feasible slot with probability $p_{\mathrm{mut}}$. Retaining the global-best configuration ensures that the best achieved EE is monotonically non-decreasing across iterations. This D-PSO procedure forms the outer loop of Algorithm~\ref{alg:joint} (lines 2--20), where the fitness of each particle is evaluated using the Dinkelbach-BCD procedure (lines 6--16).

\begin{algorithm}[t]
\caption{\small Proposed Algorithm for Resource Optimization}
\label{alg:joint}
\small
\begin{algorithmic}[1]
\STATE Fix the PA-to-mode assignment; initialize $N_{\mathrm{par}}$ feasible particles $\{\mathbf{Z}_f^{(0)}\}$ and velocities.
\FOR{$i=0,1,\ldots,I_{\mathrm{PSO}}-1$}
\FOR{$f=1,\ldots,N_{\mathrm{par}}$}
\STATE Set $\mathbf{x}$ from $\mathbf{Z}_f^{(i)}$; compute effective channels via \eqref{eq:effective_channel}.
\STATE Assign users to modes as in Section~\ref{subsec:user_mode_assignment}.
\STATE Initialize $\mathbf{q}$ and set $\iota^{(0)}=0$.
\FOR{$\tau=0,1,\ldots,I_{\mathrm{D}}-1$}
\REPEAT
\STATE Update $\mathbf{V}$ via \eqref{eq:mmse} and $\boldsymbol{\omega}$ via \eqref{eq:weights}.
\STATE Solve $\mathcal{P}_2$ to update $\mathbf{q}$, $\mathbf{C}$, and $\mathbf{t}^{\mathrm{c}}$.
\UNTIL{$\|\mathbf{q}^{(b)}-\mathbf{q}^{(b-1)}\|_2/\|\mathbf{q}^{(b-1)}\|_2\leq\epsilon_{\mathrm{BCD}}$ or $I_{\mathrm{BCD}}$ iterations}
\IF{$R_{\mathrm{sum}}^{(\tau)}-\iota^{(\tau)}P_{\mathrm{tot}}^{(\tau)}\leq\epsilon_{\mathrm{D}}$}
\STATE \textbf{break}
\ENDIF
\STATE Update $\iota^{(\tau+1)}$ via \eqref{eq:dinkelbach_update}.
\ENDFOR
\STATE Set the fitness to the resulting EE ($-\infty$ if infeasible); update $\mathbf{B}_f^{(i)}$.
\ENDFOR
\STATE Update $\mathbf{B}^{\star(i)}$; update all particles via \eqref{eq:dpso_velocity}, rounding, repair, and mutation.
\ENDFOR
\STATE \textbf{Output:} $\mathbf{B}^{\star}$ and the corresponding $\mathbf{q}$, $\mathbf{C}$, and $\mathbf{V}$.
\end{algorithmic}
\end{algorithm}

\subsubsection{\textbf{Complexity analysis}}
\label{subsec:complexity}
In each BCD iteration, computing the covariance matrices and MMSE-based receive combining vectors for all $SK$ users requires a computational complexity of $\mathcal{O}(SK(SMN_r^2+N_r^3))$. Furthermore, $\mathcal{P}_2$ comprises $N_{\mathrm{v}}=2S(M+K)$ optimization variables and is solved using an interior-point method with an approximate complexity of $\mathcal{O}(N_{\mathrm{v}}^{3.5})$. Accordingly, the computational complexity of Algorithm \ref{alg:joint} can be expressed as
\begin{equation}
\mathcal{O}\Big(I_{\mathrm{PSO}}N_{\mathrm{par}}I_{\mathrm{D}}I_{\mathrm{BCD}}\big[SK(SMN_r^2+N_r^3)+N_{\mathrm{v}}^{3.5}\big]\Big),
\label{eq:complexity}
\end{equation}
where $I_{\mathrm{PSO}}$, $I_{\mathrm{D}}$, and $I_{\mathrm{BCD}}$ denote the maximum numbers of D-PSO, Dinkelbach, and BCD iterations, respectively. The computational complexity scales polynomially with the system dimensions for fixed iteration limits.

\begin{table}[t]
\centering
\caption{Simulation Parameters.}
\label{tab:params}
\footnotesize
\renewcommand{\arraystretch}{1.2}
\begin{tabular}{@{}>{\raggedright\arraybackslash}p{0.64\columnwidth}>{\raggedright\arraybackslash}p{0.32\columnwidth}@{}}
\hline\hline
\rowcolor{headblue}
\multicolumn{1}{c}{\textcolor{white}{\textbf{Parameter}}} & \multicolumn{1}{c}{\textcolor{white}{\textbf{Value}}} \\ \hline
\rowcolor{groupblue}
\multicolumn{2}{c}{\textbf{System and Channel Parameters}}\\
Carrier frequency ($f_c$), Bandwidth ($B$) & $28$~GHz, $100$~MHz \\
\rowcolor{rowgray}
Noise power ($\sigma^2$) & $-87$~dBm \\
Service area ($D_x\times D_y$), Waveguide height ($z_{\mathrm{w}}$) & $30\times14$~m$^2$, $2$~m \\
\rowcolor{rowgray}
Segments ($S$), PAs per segment ($N$) & $3$, $4$ \\
Guided modes ($M$), Users per segment ($K$) & $2$, $4$ \\
\rowcolor{rowgray}
Receive antennas ($N_r$), Antenna spacing ($d_r$) & $2$, $0.5\lambda$ \\
Blockage parameter ($\phi$) & $0.02$ \\
\rowcolor{groupblue}
\multicolumn{2}{c}{\textbf{Waveguide Parameters}}\\
Propagation constants ($\beta_1$, $\beta_2$) & $638.8$, $999.0$~rad/m \\
\rowcolor{rowgray}
Attenuation coefficient ($\nu_m$), Coupling factor ($\mu_m$) & $0.02$~Np/m, $0.95$ \\
Candidate PA positions ($N_{\mathrm{slot}}$), Min.\ PA spacing ($d_{\min}$) & $50$, $0.1$~m \\
\rowcolor{groupblue}
\multicolumn{2}{c}{\textbf{Power and QoS Parameters}}\\
Max.\ transmit power ($P_{\max}$), Min.\ rate ($R_{\mathrm{req}}$) & $30$~dBm, $0.8$~bps/Hz \\
\rowcolor{rowgray}
Amplifier efficiency ($\zeta$), Circuit power ($P_{\mathrm{cir}}$) & $0.38$, $5$~W \\
\rowcolor{groupblue}
\multicolumn{2}{c}{\textbf{Algorithm Parameters}}\\
Correlation penalty ($\varepsilon$), Correlation threshold ($c_{\mathrm{th}}$) & $0.15$, $0.95$ \\
\rowcolor{rowgray}
D-PSO particles ($N_{\mathrm{par}}$), D-PSO iterations ($I_{\mathrm{PSO}}$) & $15$, $10$ \\
D-PSO coefficients ($a_0$, $a_1$, $a_2$), Mutation probability ($p_{\mathrm{mut}}$) & $0.7$, $1.5$, $1.5$, $0.2$ \\
\rowcolor{rowgray}
Max.\ Dinkelbach ($I_{\mathrm{D}}$) and BCD ($I_{\mathrm{BCD}}$) iterations & $10$, $10$ \\
\hline\hline
\end{tabular}
\end{table}
\section{Numerical results}
\label{sec:results}
In this section, we evaluate the EE performance of the proposed multi-mode SWAN-enabled EDMA system employing downlink RSMA, hereafter referred to as \say{EDMA-RSMA (MM)}. For performance comparison, we consider the following benchmark schemes: (i) multi-mode SWAN-enabled EDMA employing downlink NOMA and SDMA, denoted by \say{EDMA-NOMA (MM)} and \say{EDMA-SDMA (MM)}, respectively, (ii) single-mode SWAN-enabled EDMA employing downlink RSMA, NOMA, and SDMA, denoted by \say{EDMA-RSMA (SM)}, \say{EDMA-NOMA (SM)} and \say{EDMA-SDMA (SM)}, respectively, and (iii) multi-mode conventional PASS employing downlink RSMA, NOMA, and SDMA, denoted by \say{PASS-RSMA (MM)}, \say{PASS-NOMA (MM)}, and \say{PASS-SDMA (MM)}, respectively. These comparisons aim to elucidate the individual and combined benefits of waveguide segmentation, environment-domain multiplexing, mode-domain multiplexing, and RSMA in enhancing the overall system EE. Unless otherwise specified, the simulation parameters are set as shown in Table \ref{tab:params}, with an identical minimum rate requirement $R_{s,k}^{\min}=R_{\mathrm{req}}$, $\forall s,k$. Furthermore, to ensure a consistent performance comparison, the same network realization is considered across all schemes wherever applicable, and an identical user-to-mode assignment strategy is adopted across all multi-mode schemes.
\par For the NOMA-based schemes, the signals of users sharing the same guided mode are superimposed, with the decoding order determined according to their effective channel gain-to-interference-plus-noise ratios \cite{ali2016mimonoma}. In contrast, for the SDMA-based schemes, each user directly decodes its intended stream while treating the remaining streams as interference. Furthermore, to investigate the benefits of the proposed PA position optimization strategy, we consider two additional PA placement strategies, namely, uniform PA placement (also denoted as \say{UPA} in the figures), wherein the PAs are equally spaced, and random PA placement (also denoted as \say{RPA} in the figures), wherein the results are averaged over ten randomly generated feasible PA configurations. For both placement strategies, the transmission resources are optimized while keeping the PA positions fixed.

\begin{figure}[t]
    \centering

    \begin{subfigure}[t]{\linewidth}
        \centering
        \includegraphics[scale=0.6]{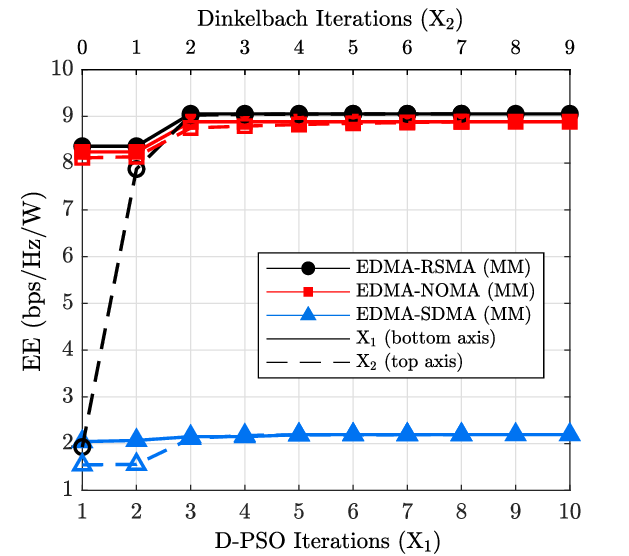}
        \caption{EE v/s D-PSO and Dinkelbach iterations.}
        \label{fig:conv_outer}
    \end{subfigure}
    \hfill
    \begin{subfigure}[t]{\linewidth}
        \centering
        \includegraphics[scale=0.6]{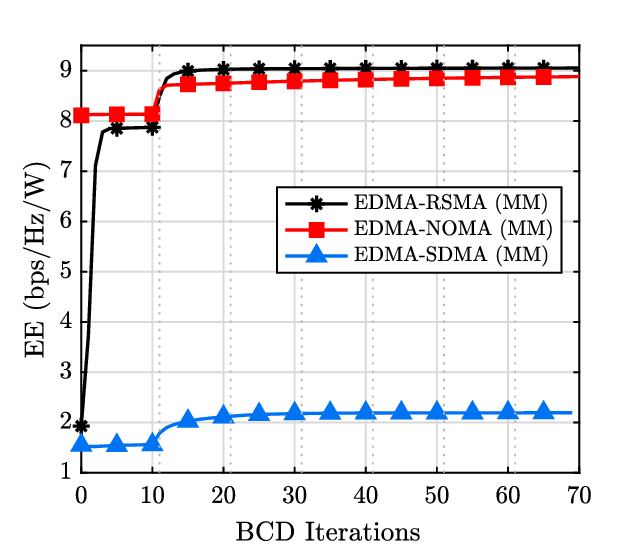}
    \caption{EE v/s cumulative BCD iterations.}
    \label{fig:conv_bcd_ee}
    \end{subfigure}

    \caption{Convergence behavior of the proposed hierarchical optimization framework.}
    \label{fig:convergence}
   % \vspace{-1.25em}
\end{figure}

\par \figurename{~\ref{fig:convergence}} illustrates the convergence behavior of the three layers of the proposed hierarchical optimization framework for $P_{\max}=30$ dBm. As observed from \figurename{~\ref{fig:convergence}}(a), the EE achieved through D-PSO is monotonically non-decreasing owing to the retention of the global-best PA configuration, converging within three iterations for EDMA-RSMA (MM) and EDMA-NOMA (MM) and five iterations for EDMA-SDMA (MM). Furthermore, Dinkelbach’s method exhibits rapid convergence, with EDMA-RSMA (MM) and EDMA-NOMA (MM) attaining their respective near-converged EE values within two iterations. \figurename{~\ref{fig:convergence}}(b) illustrates the convergence behavior of the inner WMMSE-based BCD procedure, wherein the EE progressively improves and stabilizes after approximately 20 cumulative iterations. These observations numerically demonstrate the convergence of all three layers of the proposed optimization framework.

\begin{figure*}[t]
\centering
\subfloat[]{\includegraphics[scale=0.55]{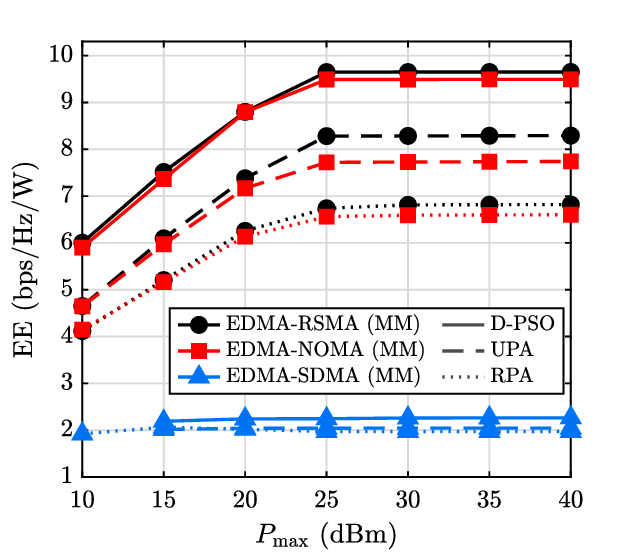}\label{fig:ee_power}}
\hfill
\subfloat[]{\includegraphics[scale=0.55]{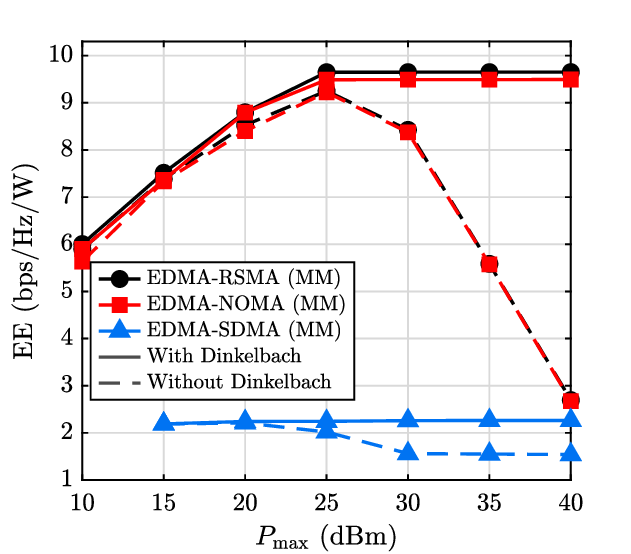}\label{fig:ee_power_dinkelbach}}
\hfill
\subfloat[]{\includegraphics[scale=0.55]{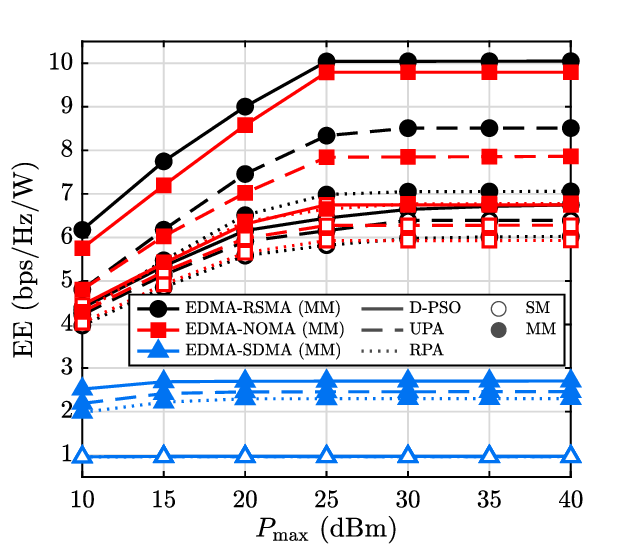}\label{fig:ee_modes}}
\caption{EE versus $P_{\max}$: (a) D-PSO, UPA, and RPA; (b) with and without Dinkelbach's method; (c) SM ($M=1$) and MM ($M=2$). In (a) and (b), $R_{\mathrm{req}}=0.8$~bps/Hz; in (c), $R_{\mathrm{req}}=0.4$~bps/Hz.}
\label{fig:power_results}
\end{figure*}

\par \figurename{~\ref{fig:power_results}}(a) illustrates the impact of $P_{\max}$ on the EE of the considered multi-mode EDMA schemes for different PA placement strategies. It can be observed that the EE of EDMA-RSMA (MM) and EDMA-NOMA (MM) increases with $P_{\max}$ upto 25 dBm, beyond which it saturates. This can be attributed to the fact that at lower values of $P_{\max}$, the available transmit power budget is fully utilized to satisfy the QoS requirements of the users and enhance the achievable sum rate. However, at higher values of $P_{\max}$, further increases in transmit power result in logarithmic improvements in the achievable sum rate while increasing the power consumption linearly. Consequently, the transmit power required to maximize the EE remains below the available transmit power budget. Furthermore, EDMA-RSMA (MM) achieves the highest EE over the entire range of $P_{\max}$, attaining an EE of 9.65 bps/Hz/W at $P_{\max}=30$~dBm, compared to 9.5 bps/Hz/W for EDMA-NOMA (MM). This can be attributed to the flexibility offered by RSMA in partially decoding co-mode interference and treating the remaining interference as noise, thereby facilitating the satisfaction of the QoS requirements of weaker users with lower transmit power. This observation is further supported by the optimized power allocation at $P_{\max}=30$~dBm, wherein 56.6\% and 43.4\% of the total allocated transmit power are assigned to the common and private streams, respectively. Accordingly, each common stream receives, on average, approximately 2.6 times the power allocated to an individual private stream, despite the absence of an explicit power-ordering constraint, as discussed in Remark \ref{rem:power_split}. Moreover, only 0.38 W of the available 1 W transmit power budget is utilized to maximize the EE. In contrast, EDMA-SDMA (MM) achieves an EE of approximately 2 bps/Hz/W, which remains nearly independent of $P_{\max}$. This is because the streams associated with the same guided mode share an identical effective channel at each user, rendering receive combining ineffective in independently suppressing co-mode interference and consequently limiting the EE performance. It can also be observed that D-PSO consistently outperforms both UPA and RPA across all the considered schemes. Particularly, at $P_{\max}=30$~dBm, D-PSO enhances the EE of EDMA-RSMA (MM) by approximately 16\% and 42\% compared to UPA and RPA, respectively. These improvements can be attributed to the ability of the proposed PA position optimization strategy to jointly exploit the in-waveguide phase variations and free-space propagation characteristics of the effective channels, thereby strengthening the desired signals while mitigating inter-mode and inter-segment interference.

\begin{figure*}[t]
\centering
\subfloat[]{\includegraphics[scale=0.57]{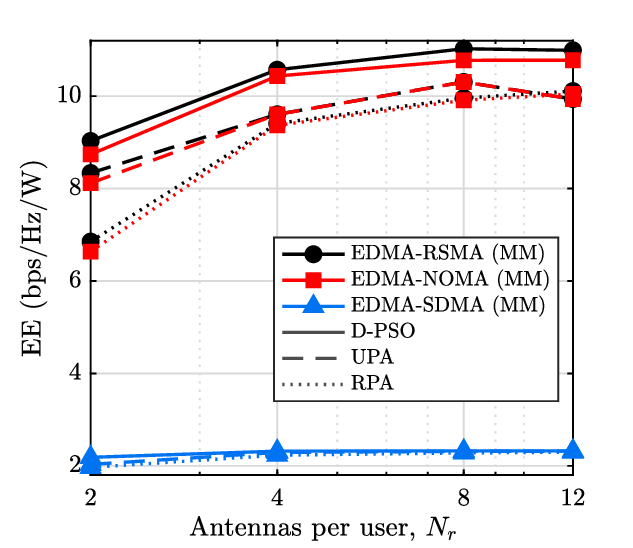}\label{fig:ee_nr}}
\hfill
\subfloat[]{\includegraphics[scale=0.57]{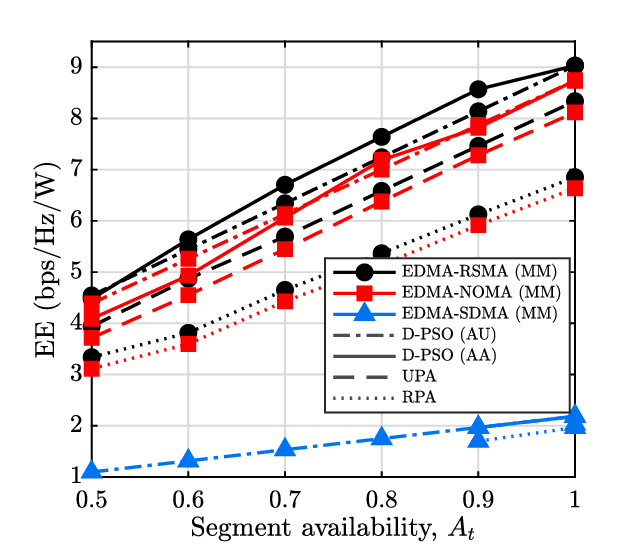}\label{fig:ee_availability}}
\hfill
\subfloat[]{\includegraphics[scale=0.57]{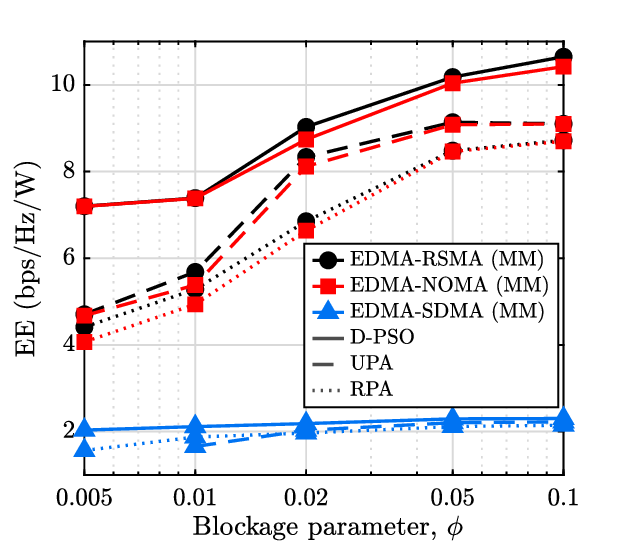}\label{fig:ee_blockage}}
\caption{EE of the considered schemes with D-PSO, UPA, and RPA versus (a) number of receive antennas $N_r$; (b) segment availability $A_t$; and (c) blockage parameter $\phi$.}
\label{fig:ee_avail_nr_blockage}
\end{figure*}

\par \figurename{~\ref{fig:power_results}}(b) illustrates the benefit of incorporating Dinkelbach's method into the proposed framework. To ensure a fair comparison, both designs employ D-PSO-based PA placement and the same WMMSE-based BCD procedure. The only difference is that the design without Dinkelbach's method fixes $\iota=0$ in $\mathcal{P}_1$, and hence in $\mathcal{P}_2$, thereby disregarding the power consumption during resource allocation. It can be observed that, at lower values of $P_{\max}$, both designs achieve comparable EE, since the entire power budget is required to satisfy the QoS constraints. However, as $P_{\max}$ increases, the EE achieved without Dinkelbach's method first increases, attains its peak at $P_{\max}=25$~dBm, and subsequently deteriorates significantly, since this design continues to utilize the entire power budget, while the achievable rate increases only logarithmically. In contrast, by explicitly addressing the fractional nature of the EE maximization problem, Dinkelbach's method facilitates an effective trade-off between the achievable sum rate and the associated power consumption. Consequently, once the EE-maximizing operating point is reached, a further increase in $P_{\max}$ does not increase the allocated transmit power, resulting in the saturation of the EE. In particular, at $P_{\max}=40$~dBm, EDMA-RSMA (MM) achieves an EE of $9.65$~bps/Hz/W with Dinkelbach's method, compared with only $2.7$~bps/Hz/W without it, i.e., approximately $3.6$ times higher. Similar trends are observed for EDMA-NOMA (MM) and EDMA-SDMA (MM), highlighting the effectiveness of incorporating Dinkelbach's method into the proposed optimization framework.
\par \figurename{~\ref{fig:power_results}}(c) illustrates the impact of the number of guided modes on the EE of the considered EDMA schemes for different PA placement strategies. For SM cases, all the users within each segment are served by the same guided mode and consequently share the same effective channel at their respective receivers. Since the resulting co-mode interference cannot be independently suppressed through receive combining, the maximum achievable minimum SINR for EDMA-SDMA (SM) is upper bounded by $\frac{1}{3}$. Consequently, EDMA-SDMA (SM) becomes infeasible for a minimum rate requirement of $R_{\mathrm{req}}>\log_2(1+1/3)\approx0.415$ bps/Hz. Hence, to facilitate a performance comparison between single-mode and multi-mode operations, we consider $R_{\mathrm{req}}=0.4$ bps/Hz. It can be observed that, under single-mode operation, EDMA-RSMA (SM) and EDMA-NOMA (SM) significantly outperform EDMA-SDMA (SM), owing to their ability to manage co-mode interference through rate splitting and SIC, respectively, whereas EDMA-SDMA (SM) achieves an EE of only approximately 1 bps/Hz/W. Increasing the number of guided modes from $M$=1 to $M=2$ halves the number of users associated with each guided mode while introducing an additional effective mode-domain channel at each user. Consequently, the additional DoFs offered by multi-mode operation facilitate the separation of users across different guided modes, thereby alleviating co-mode interference and substantially enhancing the EE of all the considered schemes. In particular, at $P_{\max}=30$~dBm, the EE achieved by EDMA-RSMA with D-PSO increases from $6.65$~bps/Hz/W to $10$~bps/Hz/W when transitioning from single-mode to multi-mode operation. Interestingly, EDMA-SDMA exhibits the largest relative improvement, with its EE increasing by a factor of approximately $2.7$. This can be attributed to the fact that, unlike RSMA and NOMA, SDMA relies on the separation of users across guided modes to alleviate co-mode interference under the considered transmission framework. These observations demonstrate the benefits of exploiting mode-domain multiplexing in SWAN-enabled EDMA systems and further highlight the importance of employing advanced multiple access techniques to manage the residual co-mode interference.
\par \figurename{~\ref{fig:ee_avail_nr_blockage}}(a) illustrates the impact of the number of receive antennas per user on the EE of the considered multi-mode EDMA schemes. It can be observed that increasing $N_r$ from $2$ to $8$ improves the EE of EDMA-RSMA (MM) and EDMA-NOMA (MM) by approximately 22\%, beyond which the EE saturates. This can be attributed to the enhanced interference suppression capability of MMSE-based receive combining with an increasing number of receive antennas. However, since co-mode interference cannot be independently suppressed through receive combining, further increasing $N_r$ yields negligible EE improvements. This also explains why the EE of EDMA-SDMA (MM) remains nearly constant at approximately 2.2 bps/Hz/W, owing to its co-mode interference-limited performance. Furthermore, the EE improvement achieved by D-PSO over RPA decreases from approximately 32\% at $N_r=2$ to approximately $9\%$ at $N_r=12$, indicating that receive combining partially compensates for suboptimal PA placement. Nevertheless, EDMA-RSMA (MM) consistently achieves the highest EE across all considered values of $N_r$.
\par \figurename{~\ref{fig:ee_avail_nr_blockage}}(b) illustrates the impact of waveguide segment availability on the EE of the considered multi-mode EDMA schemes, wherein an identical availability is assumed across all segments. It can be observed that the EE of all schemes increases almost linearly with $A_t$. Particularly, for EDMA-RSMA (MM) with D-PSO, the EE increases from $4.55$~bps/Hz/W at $A_t=0.5$ to $9.05$ bps/Hz/W at $A_t=1$. This can be attributed to the fact that lower segment availability reduces the effective achievable rates, thereby necessitating higher transmit power to satisfy the minimum rate requirements of the users. Furthermore, accounting for segment availability during PA position optimization yields higher EE than optimizing the PA positions under the assumption of fully operational waveguide segments, with an improvement of approximately $5\%$ at $A_t=0.9$. Nevertheless, EDMA-RSMA (MM) consistently achieves the highest EE across all considered values of $A_t$, owing to its flexibility in common-rate allocation, which facilitates the satisfaction of the QoS requirements of the users under reduced segment availability.
\par \figurename{~\ref{fig:ee_avail_nr_blockage}}(c) illustrates the impact of the blockage parameter $\phi$ on the EE of the considered multi-mode EDMA schemes. Since blockage affects only the inter-segment links, increasing $\phi$ reduces inter-segment interference while leaving the intra-segment links unaffected. Consequently, the EE of EDMA-RSMA (MM) and EDMA-NOMA (MM) increases with $\phi$, with EDMA-RSMA (MM) employing D-PSO exhibiting an improvement from 7.2 to 10.65 bps/Hz/W. In contrast, the EE of EDMA-SDMA (MM) increases only marginally from approximately 2 to 2.3 bps/Hz/W, owing to its co-mode interference-limited performance. Interestingly, at lower values of $\phi$, EDMA-RSMA (MM) and EDMA-NOMA (MM) achieve comparable EE owing to the dominance of inter-segment interference. However, as $\phi$ increases, co-mode interference becomes increasingly dominant, thereby highlighting the superior interference management capability of RSMA. Furthermore, the EE improvement achieved by D-PSO over UPA for EDMA-RSMA (MM) decreases from approximately 64\% at $\phi$=0.005 to 17\% at $\phi=0.1$, demonstrating the greater significance of PA position optimization in environments characterized by stronger inter-segment interference.
% \begin{figure}[t]
%   \centering
%   \includegraphics[scale=0.5\columnwidth]{Results/EE_Vs_Segment_Fixed_user_with_S1_line.eps}
%   \caption{EE versus number of segments $S$ for a fixed total of $24$ users, i.e., $K=24/S$ users per segment ($R_{\mathrm{req}}=0.1$ bps/Hz).}
%   \label{fig:ee_segment_total}
% \end{figure}
\par Now, to investigate the impact of waveguide segmentation on the EE of the considered schemes, we consider two scenarios: (i) a fixed total number of users across the service area and (ii) a fixed number of users per segment. In both scenarios, we consider $R_{\mathrm{req}}=0.1$ bps/Hz to facilitate the feasibility of configurations involving a larger number of users per guided mode. Since the total waveguide length remains fixed, increasing $S$ reduces the length of individual waveguide segments while increasing the number of available RF chains. Moreover, shorter waveguide segments reduce the in-waveguide propagation losses and facilitate the establishment of shorter PA-to-user links. However, increasing $S$ also reduces the spatial separation between neighboring segments, potentially increasing the LoS probability of inter-segment links and, consequently, the inter-segment interference. 
\begin{figure}[t]
  \centering
  \includegraphics[scale=0.6]{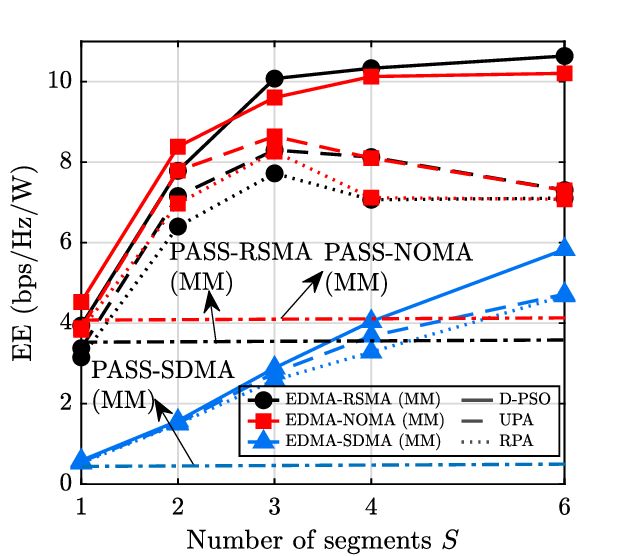}
  \caption{EE versus the number of segments $S\in\{1,2,3,4,6\}$ for a fixed total of $24$ users, i.e., $K=\frac{24}{S}$ users per segment ($R_{\mathrm{req}}=0.1$~bps/Hz).}
  \label{fig:ee_segment_total}
  %\vspace{-1.25em}
\end{figure}
\par \figurename{~\ref{fig:ee_segment_total}} illustrates the impact of waveguide segmentation on the EE of the considered schemes for a fixed total of $24$ users, i.e., $K=\frac{24}{S}$. Increasing $S$ from $1$ to $6$ reduces the number of users sharing each guided mode from $12$ to $2$, thereby alleviating co-mode interference. Consequently, the EE of EDMA-RSMA (MM) with D-PSO increases from approximately $3.9$~bps/Hz/W at $S=1$ to $10.1$~bps/Hz/W at $S=3$, beyond which it saturates. It is worth noting that, for $S\leq2$, EDMA-NOMA (MM) slightly outperforms EDMA-RSMA (MM). In this regime, each guided mode serves six or more users, and the multi-layer SIC of NOMA removes a larger portion of the co-mode interference than the single common stream of 1-layer RSMA. As the number of users per mode decreases, RSMA regains its advantage and achieves the highest EE for $S\geq3$. Furthermore, the superiority of the RSMA- and NOMA-based schemes over their SDMA-based counterparts is more pronounced for smaller $S$, owing to the larger number of users sharing each guided mode. As the number of users per guided mode decreases, the EE of EDMA-SDMA (MM) increases from approximately $0.55$~bps/Hz/W at $S=1$ to $5.85$~bps/Hz/W at $S=6$. Interestingly, for UPA and RPA, the EE of the RSMA- and NOMA-based schemes first increases and then decreases beyond $S=3$, since the increased inter-segment interference outweighs the benefits of further segmentation. In contrast, D-PSO mitigates this degradation by adapting the PA positions to the reduced segment dimensions. Consequently, for EDMA-RSMA (MM), the EE gain of D-PSO over UPA increases with $S$, reaching approximately $45\%$ at $S=6$. Moreover, the EE of the conventional PASS-based schemes is independent of $S$, owing to the absence of waveguide segmentation, and coincides with that of the EDMA-based schemes at $S=1$. As $S$ increases, the EDMA-based schemes significantly outperform their PASS-based counterparts, owing to the additional DoFs offered by the independently fed segments, the reduced propagation losses, and the alleviated co-mode interference. These observations highlight the combined benefits of SWAN-enabled EDMA and PA position optimization in enhancing the EE.

\begin{figure}[t]
  \centering
  \includegraphics[scale=0.65]{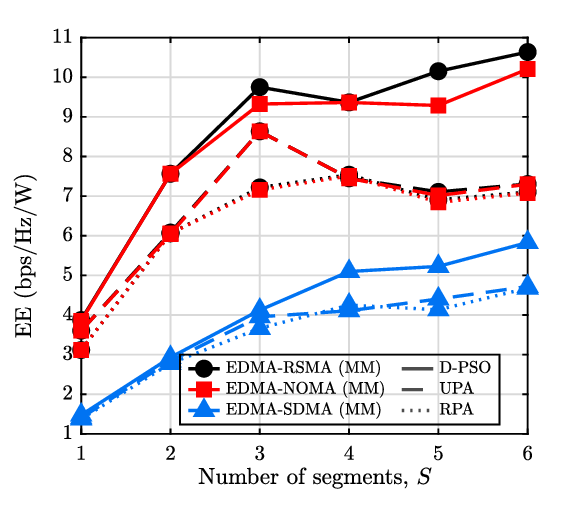}
  \caption{EE versus number of segments $S$ for a fixed number of users per segment, $K=4$ ($R_{\mathrm{req}}=0.1$ bps/Hz).}
  \label{fig:ee_segment_perseg}
  %\vspace{-1em}
\end{figure}
\par \figurename{~\ref{fig:ee_segment_perseg}} illustrates the impact of waveguide segmentation on the EE of the considered schemes for a fixed number of users per segment, i.e., $K=4$, with $S\in\{1,\ldots,6\}$. Accordingly, the total number of users increases as $4S$, while each guided mode serves two users. Note that, at $S=6$, the configurations considered in \figurename{~\ref{fig:ee_segment_total}} and \figurename{~\ref{fig:ee_segment_perseg}} are identical, yielding the same EE. The EE of EDMA-RSMA (MM) with D-PSO increases substantially from $3.85$~bps/Hz/W at $S=1$ to $9.75$~bps/Hz/W at $S=3$, owing to the additional RF chains and users associated with each new segment. Beyond $S=3$, the EE increases gradually, with a slight degradation at $S=4$ owing to the stronger inter-segment interference. In contrast, the EE of EDMA-SDMA (MM) increases consistently with $S$, as the benefits of shorter serving links outweigh the adverse effects of the increased inter-segment interference. Similar to \figurename{~\ref{fig:ee_segment_total}}, the EE achieved with UPA and RPA deteriorates beyond three to four segments, whereas D-PSO maintains its performance. These observations confirm that dividing the waveguide into independently fed segments, each serving its own group of users, substantially enhances the EE.

\balance
\section{Conclusion}
\label{sec:conclusion}
In this paper, we investigated EE maximization for multi-mode SWAN-enabled EDMA employing downlink RSMA. In particular, we characterized the effective mode-domain channels and derived the corresponding SINR and achievable rate expressions by accounting for co-mode, inter-mode, and inter-segment interference, as well as waveguide segment availability. Subsequently, we proposed a hierarchical optimization framework combining D-PSO, Dinkelbach’s method, and WMMSE-based BCD to jointly optimize the PA positions, common- and private-stream powers, common-rate allocations, and receive combining vectors. Numerical results demonstrated the superior EE performance of the RSMA-based scheme over its NOMA- and SDMA-based counterparts. Furthermore, the results revealed that while increasing the number of guided modes alleviates co-mode interference, increasing the number of receive antennas yields limited EE improvements when co-mode interference becomes dominant. The proposed PA position optimization strategy achieved substantial EE improvements over uniform and random PA placement, particularly in scenarios characterized by stronger inter-segment interference. Moreover, accounting for waveguide segment availability during PA position optimization further enhanced the EE performance. The numerical results also demonstrated that appropriate waveguide segmentation, in conjunction with PA position optimization, substantially improves the EE performance over conventional PASS. Overall, these findings highlight the potential of jointly exploiting waveguide segmentation, environment-domain multiplexing, mode-domain multiplexing, and RSMA for realizing energy-efficient multi-user wireless communication systems.

\bibliographystyle{IEEEtran}
\bibliography{reference}

\end{document}